\documentclass[%
 reprint,
 amsmath,amssymb,
 aps,
 floatfix,
]{revtex4-2}

\usepackage{hyperref}
\usepackage{graphicx}% Include figure files
\usepackage{dcolumn}% Align table columns on decimal point
\usepackage{bm}% bold math
\begin{document}

\preprint{APS/123-QED}

\title{Modeling Weak-Strong Beam-Beam Maps with Scaled Symplectic Neural Networks}% Force line breaks with \\

\author{William Fung}
\affiliation{Department of Physics and Astronomy, Michigan State University, East Lansing, MI 48824, USA}

\author{Yue Hao}
\affiliation{Department of Physics and Astronomy, Michigan State University, East Lansing, MI 48824, USA}

\author{Derong Xu}
\affiliation{Brookhaven National Laboratory, Upton, NY 11973, USA}%

\author{Yi-Kai Kan}
\affiliation{Brookhaven National Laboratory, Upton, NY 11973, USA}%

\date{\today}% It is always \today, today,

\begin{abstract}
Weak-Strong (WS) Beam-Beam Simulations are essential for single particle dynamics and beam stability analysis in modern colliders such as the Electron Ion Collider (EIC) in order to minimize luminosity degradation. Conventional methods for WS tracking, including Hirata’s synchro-betatron map, are useful for providing 6D symplectic beam-beam simulations. Recently, Symplectic Neural Networks (SympNets) have provided a framework for learning symplectic maps, and Beam-Beam Simulations can benefit from surrogate modeling in potential speed up and in better understanding these maps. However, the highly nonlinear WS map and disparate characteristic scales of phase-space coordinates in beam-beam data make training the map difficult to achieve a reasonable accuracy. In this paper, we enhance existing ridge-based SympNets (R-SympNets) by incorporating multiple scaling parameters into the SympNet architecture. We demonstrate the learned scaled R-SympNet model improves the standard R-SympNet model when compared to conventional WS tracking. This is evaluated through Frequency Map Analysis (FMA) and Emittance evolution although the model shows discrepancies in long-term emittance, especially in the vertical plane. The scaled R-SympNet is also shown to learn phase-space trajectories and resonance islands of more complex beam-beam maps, provided the linear beam-beam tune shift is accounted for. These evaluations assess the capability of scaled R-SympNets to reproduce the nonlinear dynamics and provide a foundation for future modeling of beam-beam maps.
\end{abstract}

\maketitle

%\tableofcontents

\section{\label{sec:Introduction} Introduction}
One of the most limiting factors of high-luminosity interactions in particle colliders is the nonlinear interaction between colliding beams, i.e., the beam-beam effect \cite{herr2016beam}. In preparation for the upcoming EIC, beam-beam simulations have been used to understand nonlinear dynamics and evaluate operating conditions at the interaction region (IR). Two conventional simulation types are weak-strong and strong-strong simulations. In the WS approximation, the strong beam distribution primarily provides an electromagnetic, nonlinear kick to particles in the weak beam. The weak beam's trajectories are then subsequently tracked. Unlike strong-strong simulations, which considers the evolution of both beams due to opposing fields, WS simulations are useful for studying single-particle stability, nonlinear resonances and tune shifts \cite{Papaphilippou1999}.

% ###
To model WS interactions with crossing angle, we used a synchrobetatron map \cite{hirata1992symplectic, hirata1995analysis}. This model ensures the map is symplectic in six dimensional phase space by accounting for the beam's energy changes when calculating the transverse beam-beam interaction. The map implements longitudinal slicing of the strong beam to account for finite bunch length and collisions at different longitudinal positions. Recent studies \cite{xu2024enhanced} have also extended the formulation to include explicit longitudinal position changes of the weak beam due to the strong beam for more accurate treatment of longitudinal variations during collisions.

% Despite preserving symplecticity, these tracking methods can become computationally expensive when computing a larger number of particles over many turns. Long term WS tracking can require millions of macro-particles over millions of revolutions, resulting in substantial computational costs while only corresponding to a short time interval in EIC operations. Furthermore, the quantities of interest for analysis often include derived observables from single-particle trajectories such as tune-shifts, frequency diffusion, and emittance evolution. Therefore, a surrogate model could be used to train on a limited number of turns, reduce inference-based computational costs and reproduce these dynamical observables. These models could facilitate studies of long-term analyses of nonlinear beam dynamics

% not only in beam-beam studies, but also in other potentially long-term simulations of nonlinear symplectic maps. (other sources?)

% ###
Symplectic Neural Networks (SympNets) are currently being studied and investigated across Hamiltonian systems such as classical dynamical systems, three-body problems, and charged-particle dynamics \cite{burby2021fast, jin2020sympnets, tapley2024symplectic}. Unlike conventional neural networks, the structure-preserving property within the architecture of SympNets provides the machine learning model with symplectic constraints. A symplectic surrogate model learned from SympNets for Beam-Beam simulations has the potential for accurate symplectic modeling and enhanced computational performance. However, the small scales of canonical phase space coordinates provided by the beam-beam data differ by several orders of magnitude, presenting numerical challenges in learning the nonlinear dynamics of the map. In this work, we develop a scaled version of the R-SympNet architecture that incorporates coordinate normalization and scaling parameters while preserving the symplectic structure of the nonlinear map. We demonstrate the scaled R-SympNet's ability to reproduce phase-space trajectories, approximate nonlinear effects through FMA, and predict long-term observables such as emittance when compared to simulation with relatively few turns for training. 
% We also investigate multi-turn models to accelerate measurements upon inference when modeling such maps.

%  We evaluate the resulting model in approximating nonlinear effects through FMA as well as reproducing long-term observables such as emittance. We also examine the model's accuracy and computational performance of single-turn and multi-turn models to assess their potential for efficient, long-term surrogate WS maps.

% A scaling methodology that makes six-dimensional R-SympNet training more practical while preserving symplecticity.
% A beam-dynamics validation of the learned maps against conventional WS tracking using FMA and emittance evolution.
% A comparison of accuracy and computational performance between single-turn and multi-turn surrogate maps.

The remaining paper is organized as follows. In Section \ref{sec:WS Sim}, the map of the WS Simulation used for tracking data is provided. Section \ref{sec:SympNets} explains the SympNet architecture and provides a scaling method to address the disparate scales of the beam-beam data. The data and training process will then be explained in Section \ref{sec:Training} and the results of these will be displayed in Section \ref{sec:Results}.

\begin{figure*}
    \centering
    \includegraphics*[width=\textwidth]{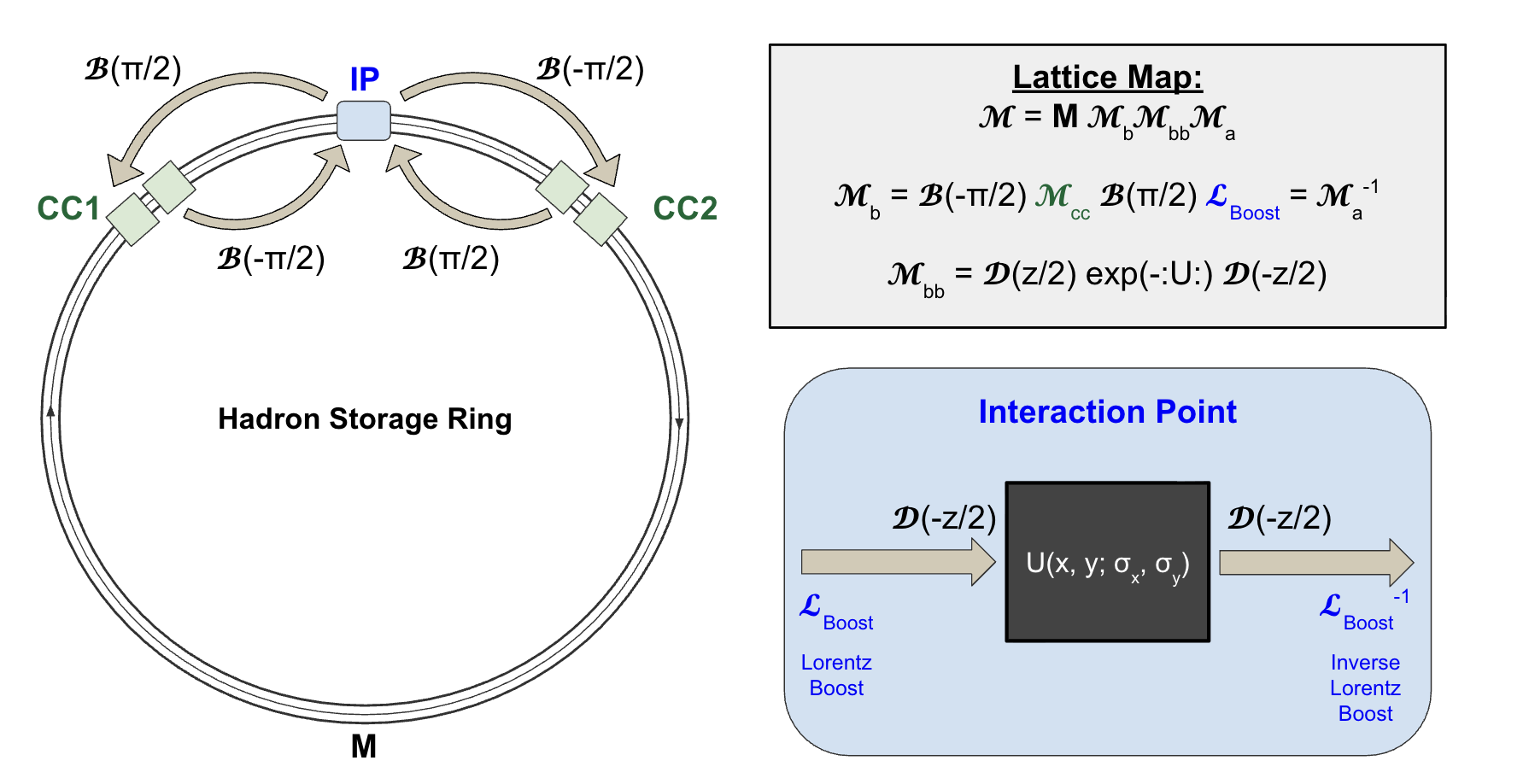}
    \caption{Schematic of the WS Beam-Beam tracking map \cite{xu2021synchrobetatron}. The proton beam starts at the interaction point, then undergoes linear transports denoted by $\mathcal{B}(\pm\frac{\pi}2)$ with the upstream crab cavities (CC1). The beam then experiences the six-dimensional beam-beam potential, then similar transformations to the downstream crab cavities (CC2). It is finally is propagated through the linear one-turn map $\bm{M}$ to obtain the complete one-turn map $\mathcal{M}$.}
    \label{fig:Lattice.png}
\end{figure*}

\section{\label{sec:WS Sim} Weak-Strong Beam-Beam Simulation Model}

\begin{table}[t]
    \centering
    \caption{Weak Proton and and Strong electron beam parameters used in the EIC WS simulation model \cite{osti_1765663}.}
    \label{table: beam_parameters}
    \begin{tabular}{lcc}
        \hline
        \hline 
        \textbf{Parameter} & \textbf{Proton} & \textbf{Electron} \\
        \hline
        Energy (GeV) & 275 & 10 \\
        Emittance $(\epsilon_x, \epsilon_y)$ (nm)
            & $11.3$ / $1.0$
            & $20$ / $1.3$ \\
        Bunch Intensity $(1\times10^{11})$
            & $0.688$
            & $1.7203$ \\
        Beam-beam parameter (H/V) 
            & $0.012$ / $0.012$ 
            & $0.072$ / $0.1$ \\
        Bunch Length $(\sigma_z)$ (m)
            & $0.06$
            & $0.7\times10^{-2}$ \\
        Beta at IP $(\beta_x^*, \beta_y^*)$ (m)
            & $0.8$ / $0.072$
            & $0.45$ / $0.056$ \\
        Transverse Tunes (H/V) 
            & $0.228,\ 0.210$
            & $0.008,\ 0.006$ \\
        Synchrotron Tune 
            & $0.010$
            & $0.069$ \\
        \hline
        \hline 
    \end{tabular}
\end{table}
% beam-beam parameter?

% However, I would briefly identify the six-dimensional phase-space variables in Section II
% $z = \pm\beta_{rel}ct$

The simulation consists of a gaussian proton bunch of 1 million macro-particles representing the weak beam and is tracked through a simplified lattice model of the EIC. Six-dimensional phase space data is represented as $Z = (p_x, p_y, dp, x, y, z)$, where $z$ is the longitudinal displacement from the bunch center and $p_x = \frac{P_x}{P_0}, p_y = \frac{P_y}{P_0}, dp = \frac{P-P_0}{P_0}$, where $P_0$ is the reference momenta and $P$ contains each particle's momenta. The phase space from the proton beam is initially collected at the interaction point (IP). The following procedure outlines the lattice that the proton beam undergoes in the tracking simulation and is also illustrated with Figure~\ref{fig:Lattice.png}.

% Does the proton beam interact with both cavities?
% 197 and 394 MHz
At the IP, the beam undergoes a Lorentz transformation $\mathcal{L}_{boost}$. It is then linearly transported with $\mathcal{B}$ and interacts with a 197 and 394 MHz thin crab cavity $\mathcal{M}_{cc}$ before being transported back to the IP. This section is denoted as $\mathcal{M}_b$, or map before the collision:

\begin{equation}\label{eq: M_b}
    \mathcal{M}_b = \mathcal{B}(-\pi/2)\mathcal{M}_{cc}\mathcal{B}(\pi/2)\mathcal{L}_{boost} = \mathcal{M}_a^{-1}
\end{equation}

This is to address the large 25 mrad crossing angle at the interaction point and to provide head-on beam-beam collisions at the IP. The beam then undergoes a series of WS beam-beam kicks according to Hirata's Synchrobeam Map denoted by $\mathcal{M}_{bb}$ from seven longitudinal slices of a gaussian electron beam \cite{xu2024enhanced}, where each kick is provided by the Bassetti-Erskine formula \cite{bassetti1980closed}. The beam goes through an identical inverse procedure at the downstream crab cavities $\mathcal{M}_a$, or map after the collision. The beam are finally transported through a $6 \times 6$ one turn map $M$ that models the lattice outside the IR. The EIC beam settings are summarized in Table~\ref{table: beam_parameters}. Six-dimensional phase space data is collected at the end of each turn.

The elements near the IP can be also summarized by the following equation \cite{xu2021synchrobetatron}:

\begin{equation}\label{eq: M_IP}
    \mathcal{M}_{IP} = \mathcal{M}_{a}\mathcal{M}_{bb}\mathcal{M}_{b} = \exp(-:\mathcal{T}\mathcal{S}U_{bb}:)
\end{equation}

% , and $\mathcal{M}_{bb}$ calculates the WS interaction from Hirata's synchrobeam map. $\mathcal{M}_{b}$ transports the beam from the end of $M$ to the collision point, and $\mathcal{M}_{a}$ transports the beam back to the start of $M$ after the beam-beam interaction. 

\noindent Where $\mathcal{S}$ and $\mathcal{T}$ are scaling and transformation operators that transport the beam to the collision point. $\mathcal{M}_{a}, \mathcal{M}_{b}, \text{ and } \mathcal{M}_{bb}$ were shown to be canonical maps, and the composition of symplectic maps are also symplectic. From Equation~(\ref{eq: M_IP}) $\mathcal{M}_{IP}$ can also be expressed as a Lie map with symplectic transport operators where $U_{bb}$ is the bi-gaussian beam-beam potential. By definition, this composition of these operators in the exponential also demonstrates symplecticity in the whole map. Synchrotron radiation and other dissipative effects were neglected in this study to retain symplecticity of the map. This shows that following this setup ensures the simulation is symplectic by construction, and its resulting phase space data will be used to train a symplectic surrogate model. 

% Specifics with the code itself?

Both beams are also flat ($\sigma_y^*/\sigma_x^* \approx 0.09$, where $\sigma_{x, y}^*$ denotes the respective transverse beam size at the IP denoted by $*$) to reflect the beam settings for the EIC in order achieve a peak luminosity of $10^{34}\text{ cm}^{-2}\text{s}^{-1}$. A small vertical beta function at IP relative to its bunch length $\sigma_z$ will result in an hourglass effect \cite{lee1994single}. Along with the crab-crossing configuration, these effects can induce synchro-betatron resonances of the form:

\begin{equation}
    m\nu_x + n\nu_y + p\nu_z + l = 0
\end{equation}

% The working point of the EIC is $\nu_x, \nu_y = (0.228, 0.210)$.

Based on the EIC working point, the two resonances families of particular interest include:

\begin{subequations}
    \begin{align}\label{eq: Major Resonances}
        4\nu_x + p\nu_z = 1 \\
        2\nu_x - 2\nu_y + p\nu_z = 0
    \end{align}
\end{subequations}

\noindent where $p \in \mathbb{Z}$. Although the WS simulation is symplectic, nonlinearities in the map can produce amplitude-dependent tune shifts, excite resonances and destabilize trajectories within the beam. An accurate surrogate model of the map must not only retain symplecticity but also the nonlinear dynamical features from the reference simulation.

\section{\label{sec:SympNets} Symplectic Neural Networks}

Neural networks are useful for learning complex systems as black boxes from their input-output data. However, conventional neural networks such as a multi-layered perceptron (MLP) do not guarantee a structure-preserving map to be learned. Although these models may accurately learn short-term dynamics, violation of symplecticity will introduce nonphysical behavior in long-term tracking. This motivates the use of symplectic constraints in learning the surrogate model.

For a Hamiltonian system with $n$ degrees of freedom, the canonical phase space coordinates can be represented by $Z=(p,q)^T\in\mathbb{R}^{2n}$ with canonical position $q$ and momenta $p$, and $n = 3$ for six dimensional phase space. A differentiable map $\Phi: Z_{k}\mapsto Z_{k+1}$ is a symplectic map if it satisfies the following:

\begin{equation}\label{eq: Symp Map Def}
    (\frac{\partial\Phi}{\partial{Z}})^T J \frac{\partial\Phi}{\partial{Z}} = J
\end{equation}

\noindent Where $\frac{\partial\Phi}{\partial{Z}}$ is the Jacobian of the map, $J$ is the symplectic matrix:

\begin{equation}
    {J} = \begin{pmatrix}
         O & I\\
        -I & O
    \end{pmatrix}
\end{equation}

\noindent and $O, I$ are the $n \times n$ zero and identity matrices, respectively. 

Hamiltonian systems evolve according to Hamilton's Equations:

\begin{subequations}\label{eq: Hamilton's Equations}
    \begin{align}
        \dot{q} = \frac{\partial q}{\partial t} = \frac{\partial H}{\partial p} \\
        \dot{p} = \frac{\partial p}{\partial t} = -\frac{\partial H}{\partial q} \\
        \Rightarrow \dot Z = -J\nabla_Z H
    \end{align}
\end{subequations}

\noindent Where $H$ is the Hamiltonian of the system. Hamiltonian Neural Networks (HNN) learn an approximation of the system's Hamiltonian by imposing Equation~\ref{eq: Hamilton's Equations} into its loss function to symplectically constraint its trajectories \cite{greydanus2019hamiltonian}. However, a symplectic integrator is then required to preserve the symplecticity the resulting discrete map \cite{chen2019symplectic}. The errors from the learned Hamiltonian and the integrator over many turns would make modeling from HNN difficult.

\subsection{\label{sec:SympNet Architecture} SympNet Architecture}

\begin{figure*}
    \centering
    \includegraphics*[width=\textwidth]{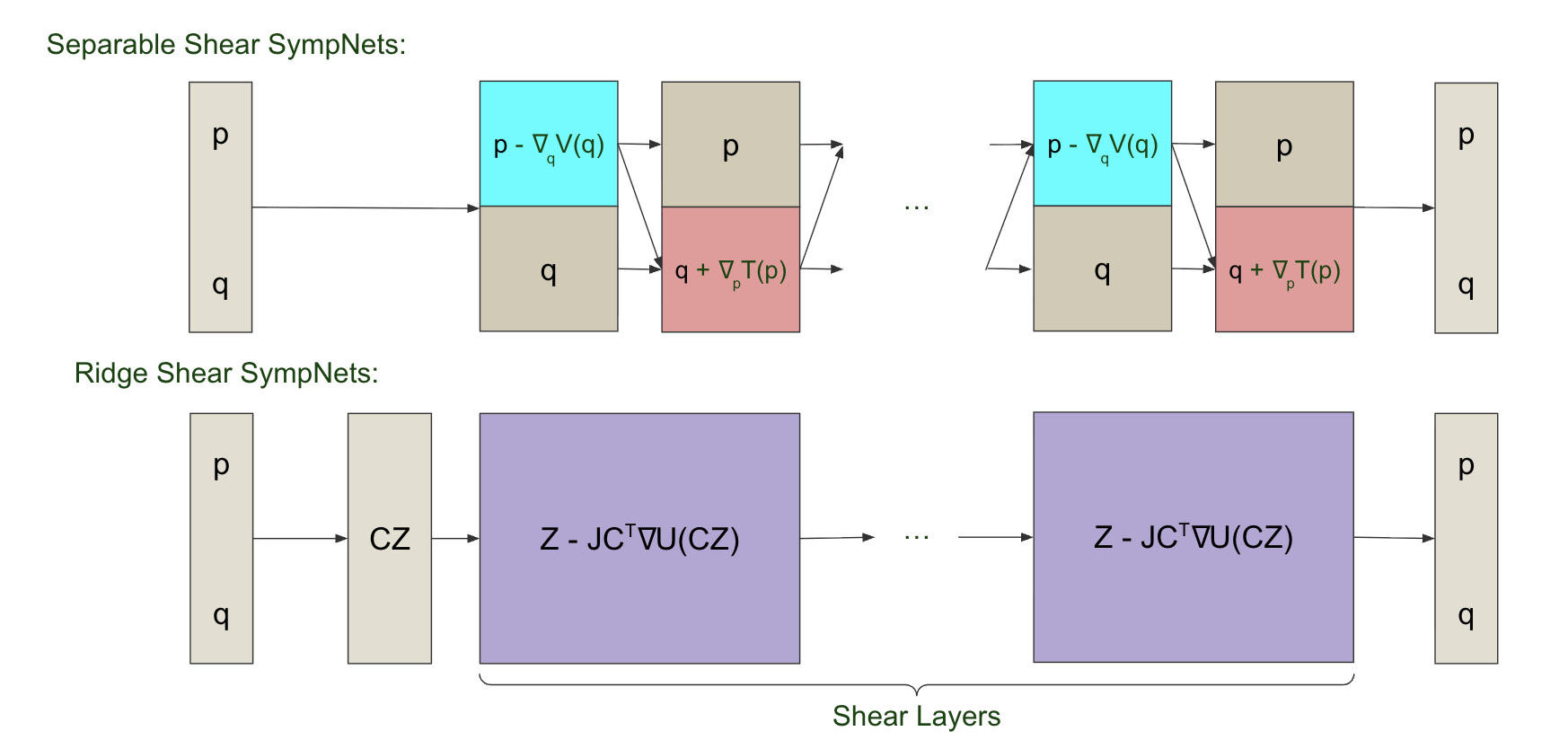}
    \caption{Functional Workflow of Separable Shear SympNets on the top and Ridge Shear SympNets on the bottom. Separable shear layers update positions and momenta separately through gradients of scalar potential and kinetic functions. Ridge shear layers use learned linear combinations of canonical coordinates. Both preserve symplecticity through the composition of symplectic shear layers}
    \label{fig:SympNets}
\end{figure*}

Symplectic Neural Networks provide an alternative approach by directly learning the map itself. Since beam-beam tracking data is naturally at the level of the map, this architecture is suitable for learning the symplectic map considered in this study. 

As the SympNet's goal is to model the true map $\Phi$, the architecture of a SympNet can be represented as the composition of smaller maps $\phi_l$, where $l \in N_l$ represents the $l^{\text{th}}$ layer, and $N_l$ is the number of composed maps called layers in a SympNet. Each map $\phi_l$ can be represented as a symplectic shear layer, which act as the building blocks for the SympNet. From Equation~\ref{eq: Hamilton's Equations}, the most elementary symplectic maps can then be of the form:

\begin{equation}\label{eq:SymplecticShearLayer}
    \phi^p:
    \begin{cases}
    p \rightarrow p - \nabla V(q)\\
    q \rightarrow q
    \end{cases}
    \qquad
    \phi^q:
    \begin{cases}
    p \rightarrow p \\
    q \rightarrow q + \nabla T(p)
    \end{cases}
\end{equation}

\noindent Where $T(p), V(q):\mathbb{R}^n \rightarrow \mathbb{R}$ represent "kinetic" and "potential" scalar functions, i.e., $H(Z) = T(p) + V(q)$ assuming a separable Hamiltonian. According to these maps, a canonical coordinate will remain unchanged while updating the conjugate pair by the gradient of $T(p) \text{ or } V(q)$, creating a shear effect between conjugate pairs. Compositions of these maps can form almost any symplectic map \cite{turaev2003polynomial}. For H\'enonNets, an equally valid construction is where the changing coordinate swaps conjugate pairs \cite{burby2021fast}.

Each $\phi^p \text{ and } \phi^q$ can be modeled as activation functions or gradient modules according to Jin et al. \cite{jin2020sympnets}. Then each map layer $\phi_l^s$ (s for separable) consists of alternating layers $\phi_l^s = \phi^q \circ \phi^p$, where $(\circ)$ is the composition function between two maps. One can then train a symplectic neural network $\hat{\Phi}$ out of these map layers to approximate $\Phi$:

\begin{equation}\label{eq:SymplecticNeuralNetwork}
    \hat{\Phi}^s = \phi_{N_l}^s \circ  ... \circ \phi_2^s \circ \phi_1^s \approx \Phi
\end{equation}

\noindent Where the flow of $Z$ on maps $\phi_l^s$ can then be summarized as:

\begin{equation}\label{eq:Flow of Separable Shear}
    \phi_l^{p/q}(Z) = Z - hJ\nabla U_l (Z)
\end{equation}

\noindent where $U_l(Z) = V_l(q)$ for $\phi_l^{p}$ or $T_l(p)$ for $\phi_l^{q}$. The Hamiltonian equations here can be integrated exactly since one set of canonical coordinates remains constant during each shear. These maps $\phi_l^s$ from Jin et al. will be referred to as separable shear maps as shown in Figure~\ref{fig:SympNets}. 

Although compositions of separable shear maps can approximate non-separable Hamiltonian maps, representing strongly coupled nonlinear dynamics such as a WS map may require a substantial number of shear layers, increasing computational runtime. To make shear maps more model efficient and expressive, Ridge-based shear maps provide an alternate parameterization where shear layers update both coordinate pairs through a linear combination. Tapley \cite{tapley2024symplectic} introduces a shear map that evolves both coordinates simultaneously ($\phi_l^r$, r for ridge). This is done by using a linear ridge transformation $C = (A, B) \in \mathbb{R}^{n\times2n}, (A, B) \in \mathbb{R}^{n\times n}$ such that the Hamiltonian layer becomes $H = U_l(Ap + Bq) = U_l(CZ)$. The resulting shear map then becomes

% This is done by using a linear ridge transformation $CZ$ such that $C \in \mathbb{R}^{n\times2n}$. It is then shown that for a Hamiltonian that is nilpotent of degree two and when $CJC^T = 0$ \cite{tapley2024symplectic}, the flow of the map can be expressed in a similar way to Equation~\ref{eq:Flow of Separable Shear}

% This is demonstrated by using a general symplectic shear layer analogous to Equation~\ref{eq:SymplecticShearLayer} which can be written of the form:

% \begin{subequations}\label{eq: General Symplectic Shear Layer}
%     \begin{align}
%         \dot{y_1} =  0\\
%         \dot{y_2} = g_2(y_1)
%     \end{align}
% \end{subequations}

\begin{equation}\label{eq:Flow of Ridge Shear}
    \phi_l^r(Z) = Z - hJC^T\nabla U_l (CZ)
\end{equation}

Equation~\ref{eq:Flow of Ridge Shear} describes a shear that depends on linear combinations of the canonical coordinates. This shear is symplectic if $CZ$ remains invariant during the flow, even if the individual coordinates $q, p$ themselves change. This constrains the Hamiltonian to be constant along the trajectory, allowing Equation~\ref{eq:Flow of Ridge Shear} to be integrated exactly. Tapley shows that this is ensured through the condition $CJC^T=0$. Therefore, $C$ can be thought of as a learned ridge "direction"  that updates both $q \text{ and } p$ simultaneously, providing a more general parameterization of symplectic transformations updated via Equation~\ref{eq:Flow of Ridge Shear}. This demonstrates how coupled, nonlinear Hamiltonian maps could be modeled more efficiently, and SympNets can be built using $\phi_l^r$ instead of $\phi_l^s$ in Equation~\ref{eq:SymplecticNeuralNetwork}.

Two types of $\phi_l^r$ in \cite{tapley2024symplectic} are discussed in this paper. For a single trainable ridge $C=w^T$, the Hamiltonian $U_l^R$ of $\phi_l^r$ can be modeled after a single ridge function:

\begin{equation}\label{eq:H of R-SympNet}
    U_{l}^R(Z) = a \sigma(w^TZ + b)
\end{equation}

\noindent Where $a, b \in \mathbb{R}$ are trainable amplitude and bias parameters unique to each layer, $w \in \mathbb{R}^{2n}$ are ridge directions unique to each layer, and $\sigma$ is the anti-derivative of a nonlinear machine learning activation function ($\sigma'$ is the activation function). $w^TJw=0$ holds for any ridge direction $w$, and consequently each ridge Hamiltonian generates an exactly integrable symplectic shear. $U_{l}^R$ can then be substituted for $U_l$ in Equation~\ref{eq:Flow of Ridge Shear} to get $\phi_{l}^R$:

\begin{equation}\label{eq:Flow of Single Ridge Shear}
    \phi_{l}^R(Z) = Z - ha\sigma'(w^TZ + b)Jw
\end{equation}

The shear map in Equation~\ref{eq:Flow of Single Ridge Shear} can be substituted into Equation~\ref{eq:SymplecticNeuralNetwork} to obtain a complete neural network consists of $N_l$ layers and $m$ sequential ridge shears. We will refer to this special case of ridge SympNets as R-SympNets.

Instead of nonlinear activation functions, ridge-type SympNets can also be modeled using polynomials of the form $p(Z) = \sum_i^d a_iZ^i$ of maximum degree $d$ as a "basis" for the Hamiltonian. In other words, a Hamiltonian can be modeled as polynomials of $q \text{ and } p$:

\begin{equation}\label{eq:H of P-SympNet}
    U_l^P = \sum_{i = 0}^d a_{i}(w^TZ)^i
\end{equation}

$U_l^P$ can also be substituted for $U_l$ in Equation~\ref{eq:Flow of Ridge Shear} to obtain $\phi_{l}^P$. We will refer to the polynomial case of ridge SympNets as P-SympNets.

Tapley and Jin et al. both demonstrate the success of SympNets for various Hamiltonian systems such as pendulum dynamics, the Hen\'on-Heiles system, and the three-body problem \cite{jin2020sympnets, tapley2024symplectic}. Although these systems model continuous Hamiltonian flows, a SympNet ultimately learns finite-time symplectic maps satisfying Eq.~\ref{eq: Symp Map Def} between states rather than continuous vector fields. In accelerator physics, turn-by-turn data is recorded at a fixed position along circular accelerators. These observations come from a symplectic system for a conservative Hamiltonian. Therefore, these data may be treated as training input-output pairs for a SympNet. This has been successfully demonstrated before by Burby et al. using an alternative SympNet architecture (Hen\'onNet) to model toroidal magnetic-field-line dynamics \cite{burby2021fast}.

\subsection{\label{sec:Scaled SympNets} Scaled SympNets}

In machine learning, scaling the data before learning a neural network model is important for the model to learn more efficiently. Features with differing magnitudes can lead to poorly conditioned gradients and slower convergence \cite{geron2022hands}. Typical scaling schemes such as a Min-Max or Standard Scaler for each feature usually improves training performance for such datasets.

Unfortunately for data from symplectic systems, these scaling transformations are not symplectic with respect to $J$, and thus do not obey Equation~\ref{eq: Symp Map Def}. Therefore, a conventional SympNet taking in coordinates normalized by such scalers would not preserve the correct geometric structure of the system and would have difficulty in learning the appropriate symplectic map.

One approach is to apply a linear symplectic transformation that preserves $J$ \cite{li2020neural}. A simple case would be to take:

\begin{equation}\label{eq: symplectic scaling}
    S = \begin{pmatrix}
        A^{-1} & O\\
        O & A
    \end{pmatrix}
\end{equation}

\noindent Where $A = \text{diag}(a_x, a_y, a_z)$. $S$ is an invertible diagonal matrix such that canonical pairs receive reciprocal scalings of the other. For example, if $\bar{x} \rightarrow a_xx$, then $\bar{p}_x \rightarrow p_x/a_x$. This transformation can be shown to be symplectic using Equation~\ref{eq: Symp Map Def} by substituting $S$ for $\frac{\partial\Phi}{\partial{Z}}$, but also restricts the normalization factors that can be selected independently for each canonical coordinate.

% \begin{equation}
%     {S_a}^T{J}{S_a} = \begin{pmatrix}
%         aI & O\\
%         O & I/a
%     \end{pmatrix}
%     \begin{pmatrix}
%          O & I\\
%         -I & O
%     \end{pmatrix}
%     \begin{pmatrix}
%         aI & O\\
%         O & I/a
%     \end{pmatrix}
%     =
%     \begin{pmatrix}
%          O & I\\
%         -I & O
%     \end{pmatrix}
%     = {J}
% \end{equation}

After this transformation, the magnitudes of the coordinates are on the order of millimeters in $x, y$, and centimeters in $z$. In Section \ref{sec:Training}, it will be explained that a  linear symplectic transport of the map will be separated from the full one-turn map, and what remains is a residual symplectic map to be learned using the R-SympNet. The difference between the input and output of the residual map will be sub-micrometer, and the magnitudes will different for each canonical pair, as shown in Figure~\ref{fig:nonlinear_difference.png}. As a result, there are numerical challenges for training the data with the current SympNet architecture.

We propose an implementation that involves introducing three scaling hyperparameters into the SympNet architecture. These values are chosen by the user based on the training data. Unlike the symplectic scaling scheme which is applied to the data outside training, these scaling hyperparameters apply scaling within the training process. Furthermore, scaling transformations only done outside training have to be inverted upon any inference calculations using the trained model. 

The first scaling hyperparameter will be referred to as input scaling, or $S_I$. This scaling factor acts as a standard scaler for each coordinate, or $S_I = \begin{pmatrix}
    S_p & O\\
    O  & S_q
\end{pmatrix}$ for example, where $S_p = \text{diag}(\sigma_{p_x}, \sigma_{p_y}, \sigma_{dp}), \text{ and } S_q = \text{diag}(\sigma_{x}, \sigma_{y}, \sigma_{z})$. $S_I$ should be invertible but not required to be symplectic as long as this is accounted for in the architecture of the SympNet itself by incorporating an inverse standard scaler $S_I^{-T} = (S_I^{-1})^T$ in the Hamiltonian kick via chain rule. In this case, $S_I^{-T} = S_I^{-1}$

To demonstrate where the scaling factor comes from, apply the scaling transformation to the coordinates $\bar{Z} = S_I^{-1}Z$. Then substituting into Equation~\ref{eq:H of R-SympNet} and taking the gradient of $U_{l}^R$ with respect to $Z$ or $\bar Z$ for a Scaled R-SympNet yields:

% \begin{equation}
%     \mathcal{H} = \sum_{i = 1}^{m}a_i\sigma(\omega^T\bar{Z} + b_i)
% \end{equation}

% \begin{equation}
%     U_{l}^r = \sum_{i = 1}^{m}a_i\sigma(\omega^T{S}^{-1}Z + b_i).
% \end{equation}

% Taking the gradient of $U_{l}^r$ gives:

% \begin{equation}
%     \nabla_{Z} U_{l}^r = \sum_{i = 1}^{m}a_i\sigma'(w^TS_I^{-1}Z + b_i)S_{I}^{-T}\omega = S_I^{-T}\nabla_{\bar{Z}} \bar{U}_{l}^r
% \end{equation}

\begin{subequations}
    \begin{gather}
        \nabla_{Z} U_{l}^R(Z) = a\sigma'(w^TS_I^{-1}Z + b)S_{I}^{-T}w \\ 
        \Rightarrow \nabla_{Z} U_{l}^R(Z) = S_I^{-T}\nabla_{\bar{Z}} U_{l}^R(\bar{Z})
    \end{gather}
\end{subequations}

From Equation~\ref{eq: Hamilton's Equations}, ${U}_{l}^R$ being a Hamiltonian slice of the SympNet map, and $\dot{\bar{Z}} = S_I^{-1}\dot{Z}$, we have:

\begin{equation}
    \dot{\bar{Z}} = -S_I^{-1}JS_I^{-T}\nabla_{\bar{Z}}\bar{H} = -\bar{J}\nabla_{\bar{Z}}\bar{H}
\end{equation}

In this case, the scaled coordinates follow a scaled version of the Hamiltonian with a scaled version of J:

\begin{equation}
    \bar{J} = S_I^{-1}JS_I^{-T} = 
    \begin{pmatrix}
        O & S_p^{-1}S_q^{-1}\\
        -S_p^{-1}S_q^{-1} & O
    \end{pmatrix} 
\end{equation}

\noindent where 
$
S_p^{-1}S_q^{-1}
=
\operatorname{diag}
\left(
\frac{1}{\sigma_{p_x}\sigma_x},
\frac{1}{\sigma_{p_y}\sigma_y},
\frac{1}{\sigma_\delta\sigma_z}
\right)
$. 

If $S_I$ were a symplectic transformation such as that of Equation~\ref{eq: symplectic scaling}, then $\bar{J} = J$. On the other hand, since $S_I$ is almost always a nonsymplectic transformation, accounting for $S_I^{-1}$ through the chain rule ensures the scaled dynamics remain Hamiltonian with respect to $\bar{J}$ as long as the scaling transformation is within training. This transformation allows the R-SympNet updates to remain symplectic in the original coordinate system.

The second scaling hyperparameter will be referred to as an output scaling $c$. This scaling factor is responsible for scaling the kick of the Hamiltonian contribution and therefore the symplectic update when the target's nonlinear residual is small. $U_{l}^R$ is then defined as:

\begin{equation}\label{eq: scaled ridge potential}
    U_{l}^R = ca\sigma(w^TS_I^{-1}Z + b)
\end{equation}

It is important to note that $c$ is distinct from the learning rate. The output scaling factor scales the Hamiltonian amplitude while the learning rate controls the parameter updates during optimization.

$c$ is chosen using a grid search. A logarithmic range of values are varied, then a small scaled SympNet of one layer is used to check the initial residual of each $c$ and choose the optimal value. If a G-SympNet by Jin et al. were used, one may consider a 2D grid search for two output parameters ($c_T, c_V$) for the two layer types $U_l = T(p) \text{ or } V(q)$. Since an R-SympNet is being used and there is only one layer type $U_{l}^r$, a 1D search such as bisection method is sufficient.

To show that the resulting map with $S_I \text{ and } c$ from Equation~\ref{eq: scaled ridge potential} is symplectic, we can calculate the full scaled map directly. We can also define a "scaled ridge direction" $v=S_I^{-T}w$ so that we have:

\begin{equation}\label{eq: scaled ridge map}
    \phi_{l}^R(Z) = Z - hca\sigma'(v^{T}Z + b)Jv
\end{equation}

The scaled ridge direction will also obey $v^{T}Jv = 0$, meaning that these specific scaled combinations of phase space coordinates will also remain invariant under $\phi_l^R$. After applying the two scaling factors, the map should still retain its symplecticity, and sequential compositions of layers ensure that the complete scaled R-SympNet is also symplectic even if the input scaling matrix $S_I$ is not symplectic.

% I don't think $c_I$ should be considered a parameter since you don't have to really find a value for it. 

However, this does not take into account the initialization of $a$. If the initial parameter $a_i^{(0)}$ is initialized to zero, the initial gradients of the parameters in the Hamiltonian kick will be suppressed. If $a_i$ randomly initialized, the magnitude of the initial kick should depend on a third scaling hyperparameter referred to as the initialization scale $c_I$:

\begin{equation}
    a_i^{(0)} = c_I\hat{a}_i
\end{equation}

\noindent Where $\hat{a}_i \sim \mathcal{N}(0, 1)$. This value is chosen such that this initialization is small but not zero. A grid search between $c \text{ and } c_I$ would not be advisable since they would produce degenerate scalings for $U_l$. Therefore, a small but reasonable value for $c_I$ may be chosen such that the ridge directions and biases adapt immediately upon training. The output scale can then be chosen via 1D grid search for R-SympNet by comparing the magnitude of the initial estimated nonlinear residual with the magnitude of the residual as shown in Equation~\ref{eq: r(c)}, aiming for initialization of $c$ for the model rather than accuracy.

% \begin{equation}
%     r(c, c_I) = \frac{\text{RMSE}(\Delta_{init}(c, c_I)) - \text{RMSE}(\Delta_{true})}{\text{RMSE}(\Delta_{true})}
% \end{equation}

\begin{equation}\label{eq: r(c)}
    r(c) = \frac{\text{RMSE}(\Delta_{init}(c))}{\text{RMSE}(\Delta_{true})}
\end{equation}

\noindent Where if $X_{true}, Y_{true}$ are the input and output data from the simulation, then $\Delta_{true} = Y_{true} - X_{true}$ is the residual of the simulation, and RMSE is the root-mean-squared-error. $\Delta_{init}(c) = Y_{pred}(c) - X_{true}$ is calculated using the prediction values $Y_{pred}$ from the SympNet. $c$ is then chosen such that $0.1 \lesssim r(c) \lesssim 1$. This heuristic calculation underestimates the initial kick to decrease the chances of exploding gradients while providing a reasonable update for the SympNet close to unity.

% Component-wise normalization is also taken into account.

\section{\label{sec:Training} Training}

\subsection{\label{sec:Data} Data}

% One nice property of SympNets is that symplecticity constrains the system which prevents major over-fitting. Therefore, there exists an amount of data required to uniquely determine a system, and any more data should be consistent with this system. 
% For Section IV.A, Training Data Generation, you would refer back to Table I rather than repeating the parameters. Section IV.A should instead specify the initial-condition distribution, sampled amplitude ranges, particle counts actually used for training, number of turns, and construction of single-turn and multi-turn input–output pairs.

The training data comes from a weak-strong beam-beam simulation described in Section\ref{sec:WS Sim} reflecting conditions from the EIC as shown in Table~\ref{table: beam_parameters}, and will be prepared for training a scaled R-SympNet. The beam size $\sigma_i$ for each coordinate is used to determine the confinement of uniformly-sampled initial conditions for tracking, with regions of $a_\sigma = \{0.5, 1, 2, 3, 4, 5\}$ and initial conditions between $[-a_\sigma\sigma_{i}, a_\sigma\sigma_{i}]$ for each coordinate. The nonlinear region of this particular map is strongest below 2$\sigma_i$, and trails off beyond 5 sigma \cite{kan2024validation}. Within each sigma region, 250 macro particles were used, or 1500 macro particles for training. Trajectories are initialized in this manner to address the beam-beam linearity and nonlinearity observed within each region. As turn number increases, filamentation from nonlinear effects become noticeable at around 100 turns.

% At the IP, 6000 initial macro-particles were used for training to reduce computational resources while enough to prevent underfitting. This data is comprised of 1000 macro particles, each pertaining to an initially confined region based on the respective axis's beam size $\sigma_i; i = x, y, z$. Initial regions within $0.5, 1, 2, 3, 4, 5\sigma_i$ were taken. The nonlinear region of our map is strongest below 2$\sigma_i$, and trails off beyond 5 sigma \cite{kan2024validation}. As turn number increases, the linear part of the beam-beam simulation affects each sigma group independently, and filamentation from nonlinear effects become noticeable at around 100 turns. 

\begin{figure*}
    \centering
    \includegraphics*[width=\textwidth]{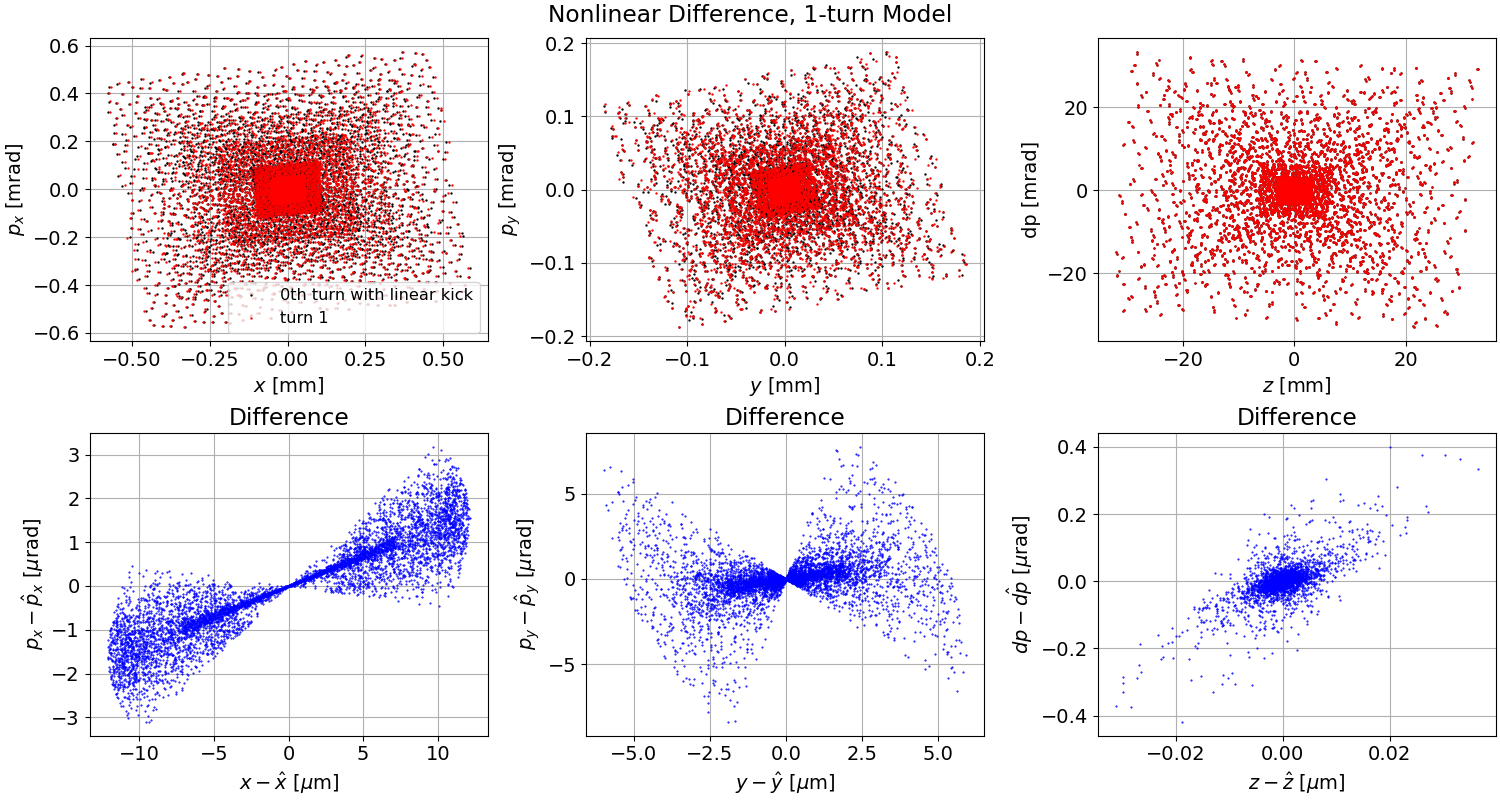}
    \caption{Comparison between $H(Z_{i})$ and $Z_{i+1} = \Phi_1(Z_{i})$. The first row displays $H(Z_{i})$ (black) and $Z_{i + 1}$ (red) separately. The coordinates are symplectically scaled as shown by the balanced scales of each conjugate pair. The second row is the difference between the two ($\Delta = \Phi_1(Z_{i}) - H(Z_{i})$) between coordinates. The scaling between coordinates in $\Delta$ are treated in the R-SympNet Loss function according to Equation \ref{eq: R-SympNet Loss Function}. The dense, central and wide, outer regions represent each sigma group.}
    \label{fig:nonlinear_difference.png}
\end{figure*}

There are 40 randomly chosen input-output pairs between turn 0 to 160 to cover more than one synchrotron period (100 turns). The first 40 turns have 20 pairs and the latter turns also have 20 pairs, with the high pair intensity at the first 40 turns to account for the transverse periods. With 1500 macro particles, there are then 60K pairs. The machine learning input $Z_i = X$ is the current turn and the corresponding output $Z_{i+1} = Y$ is the next turn, where $i < 160$ in this case denotes turn number. The data is then split into training ($80\%$) and testing sets ($20\%$) so that there are 48K training pairs and 12K testing pairs. These are split by trajectory and by sigma groups to ensure no trajectories are divided between sets. In this paper, $X, Y$ will refer to the training sets, and $\Phi_1$ will refer to true one-turn map of the system given by $Y = \Phi_1(X)$, taking the simulation as the true map. The data is symplectically scaled based on the first turn using Equation~\ref{eq: symplectic scaling} and can be seen to have equal scales between their respective axes in the first row of Figure~\ref{fig:nonlinear_difference.png}.

\subsection{\label{sec:Methods} Methods}

The objective of the training is to construct $\hat{\Phi}_1$ that approximates $\Phi_1$, where the hat indicates a measured value. To accomplish this, the training is split into three stages: obtaining the transverse linear one turn map ${M}_4$, the nonlinear longitudinal Radio Frequency (RF) map $F$, and the residual map $\hat{K}$ containing the nonlinear effects. For a typical one-turn map, the transformations from ${M}_4 \text{ and } F$ substantially outweighs the nonlinear beam-beam and other effects of the map. Therefore, it is helpful to distinguish three separate symplectic maps, then compose them at inference: $\hat{\Phi}_1 = \hat{K_1} \circ F \circ \hat{{M}}_4$.

Since training data is provided by WS simulations, it is reasonable to assume that the user has access to the parameters of the map. Therefore, ${M}_4 \text{ and } F$ is known. ${M}_4$ can be reconstructed using the transverse linear optics ($\beta_{x, y}^*, \alpha_{x,y}^*$) at the point where the beam data is collected every turn, in this case the interaction point. $F$ can be implemented with the longitudinal equations of motion using any symplectic integrator along with RF and beam parameters \cite{wiedemann2015particle}.
% Should i provide equations? or is this well known knowledge?

One could alternatively use a quadratic P-SympNet with a minimum and maximum degree of two to approximate the six-dimensional Hamiltonian. This map can be approximated using linear symplectic shears to generate the appropriate the linear Hamiltonian dynamics. The loss function for the linear map is given by the coordinate-normalized root-mean-squared error:

% If the symplectic linear map is known, the known map can be used directly as it will make nonlinear training more accurate. In the case where finding a symplectic linear one-turn map is necessary, a Quadratic P-SympNet with a minimum and maximum degree of two is suitable to approximate this Hamiltonian. Six-dimensional One-turn maps can be approximated using quadratic Hamiltonians, and the linear symplectic shears from P-SympNets generate linear Hamiltonian dynamics. The loss function for the linear map is given by the coordinate-normalized root-mean-squared error:

\begin{equation}\label{eq: P-SympNet Loss Function}
    \mathcal{L}_P = 
    \sqrt{\frac{1}{6N}\sum_{k = 1}^{N}\sum_{j = 1}^{6} \left( \frac{Y_{k,j} - \hat{Y}_{k,j}^{P}}{s_{X,j}} \right)^2}
\end{equation}

\noindent Where $N$ is the number of particles and $s_{X,j} = \text{std($X_j$)}$ for every coordinate. The Jacobian of the estimated linear model can then be extracted by using PyTorch's built-in Jacobian function to sample any point within the range of the map. This estimated Jacobian $\hat{{M}}$ should be near the known symplectic transverse linear map ${M}$, where the difference between the two is mainly due to the linear beam-beam effect incorporated into $\hat{{M}_4}$. Both methods will work.

% For the beam-beam application, ${M}$ differs slightly since there also exists the linear portion of the beam-beam map. The P-SympNet method will have the

Assuming that $\hat{{M}}$ is block diagonal, $\hat{{M}}$ can then be split into $\hat{{M}}_4$ and the longitudinal linear map $\hat{{M}}_z$. $\hat{{M}}_4$ can be symplectically treated by making the matrix $2\times2$ diagonal and applying $\hat{{M}}_4/\sqrt{\det{\hat{{M}}_4}}$.
The off-diagonal entries of $\hat{{M}}_z$ can then be used to construct a symplectic integrator for $F$, assuming the RF frequency is also known. The combination of these maps will be referred to as a hybrid map $H(Z) = F(M_4 Z)$ in this paper.

For the remaining portion of the map (referred to as the residual map), one could use a P-Sympnet with $d > 2$. However, the beam-beam potential combined with the crab crossing scheme is highly nonlinear, as polynomial approximations of the Hamiltonian require high-order expansions \cite{xu2021synchrobetatron} for desirable accuracy. While this is possible, the P-SympNet can grow unstable beyond a certain maximum degree due to exploding gradients \cite{tapley2024symplectic}. R-Sympnets are able to model nonlinear functions when no analytical polynomial function exists, however the small coordinate changes from the beam-beam potential make training difficult. This motivates the use of scaled R-Sympnets.

The hybrid portion is then separated from the data to learn the residual map as defined in Equation \ref{eq: Residual Map}. Since $\Phi_1, M_4$ and $F$ are symplectic, $K_1$ should also be symplectic. To separate $\Phi_1$ from $H$, $X$ is propagated using the hybrid map to obtain $Z_i^{(H)} = H(Z_i)$. For learning the residual map, we keep $Y_i = Z_{i+1}$ and update $X_i \rightarrow Z_i^{(H)}$, with the goal of learning the map $\hat{K}_1$ between the newly updated $X_i$ and $Y_i$. The difference $\Delta = \Phi_1(Z_{i}) - H(Z_{i})$ is illustrated in  Figure~\ref{fig:nonlinear_difference.png}, especially in the second row and is used in the loss function in Equation \ref{eq: R-SympNet Loss Function}. The figure shows that even though the data is symplectically scaled and even across conjugate pairs, the corresponding residuals are not. Furthermore, the residuals are smaller in magnitude. 

\begin{equation}\label{eq: Residual Map}
    K_1 = \Phi_1 \circ H^{-1}
\end{equation}

To address the uneven scaling across conjugate pairs, the loss function for the residual map is given by an normalized RMSE $\mathcal{L}_R$ using a scaling factor $s_{\Delta, j}$:

\begin{subequations}
    \begin{align}\label{eq: R-SympNet Loss Function}
        s_{\Delta, j} = \sqrt{\frac1N \sum_{k=1}^N[(\Delta p_{k,j})^2 + (\Delta q_{k,j})^2]} \\
        D_{\Delta} = \text{diag}(s_{\Delta, x}, s_{\Delta, y}, s_{\Delta, z}, s_{\Delta, x}, s_{\Delta, y}, s_{\Delta, z})\\
        \mathcal{L}_R = \sqrt{\frac{1}{6N} \sum_{i = 1}^{N} \| D_{\Delta}^{-1}({Y_{i} - \hat{K_1} (Z_{i}^{(H)})) \|^2_2}}
    \end{align}
\end{subequations}

\noindent Where $\Delta p_{k,j}, \Delta q_{k,j}$ are the differences in respective conjugate momenta and position indices of $X_i^{(H)}, Y_i$, and $j \in \{x, y, z\}$. $D_{\Delta}^{-1}$ is a $6\times6$ diagonal matrix of $s_{\Delta, j}^{-1}$ and is the factor normalizing $\mathcal{L}_R$. After the scaled R-SympNet is trained, it is used for inference calculations such as phase space trajectory, FMA, emittance to check the accuracy of the model compared to simulation.

\section{\label{sec:Results} Results}

% We will explore results for Single-Turn Training (using a One-Turn Model) and for Multi-Turn Training (using an N-Turn Model). Single-Turn Training asks if and how well the dynamics can be represented by a SympNet. Multi-Turn training aims to show potential speed up for a simulation in addition to accuracy. In each training, ten steps are used to train a model. For Single-Turn Training, each step is one turn; for Multi-Turn Training, each step is N turns. For $N = 10$, the 10-Turn model should be 10 times faster than the 1-Turn model.

\subsection{\label{sec:Single-Turn Training} Single-Turn Training}

\begin{figure}[!ht]
    \centering
    \includegraphics[width=\columnwidth]{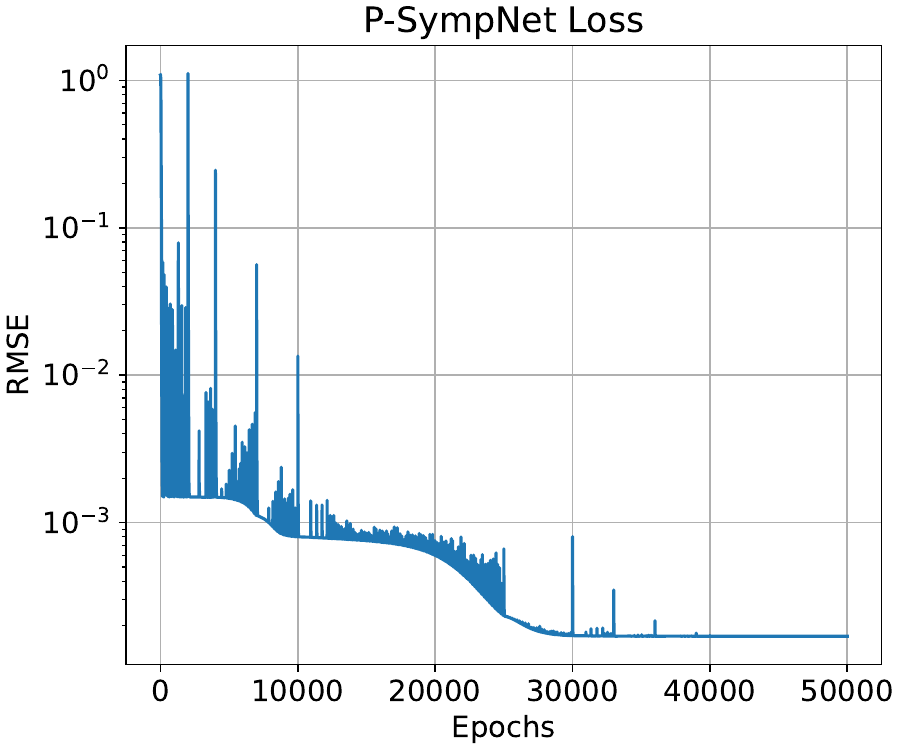}
    \caption{P-SympNet Loss function calculated according to Equation~\ref{eq: P-SympNet Loss Function}}
    \label{fig:P-SympNet_Loss}
\end{figure}

To validate the method for a linear map in \ref{sec:Methods}, A P-SympNet was trained with eight layers with learning rate with scheduling from $10^{-2}-10^{-4}$ for 50K epochs. Ten pairs containing turns $0-10$ inclusive and $200$ particles from each $a_\sigma$ region was used. The loss function is shown in Figure~\ref{fig:P-SympNet_Loss}.

\begin{figure*}
    \centering
    \includegraphics*[width=\textwidth]{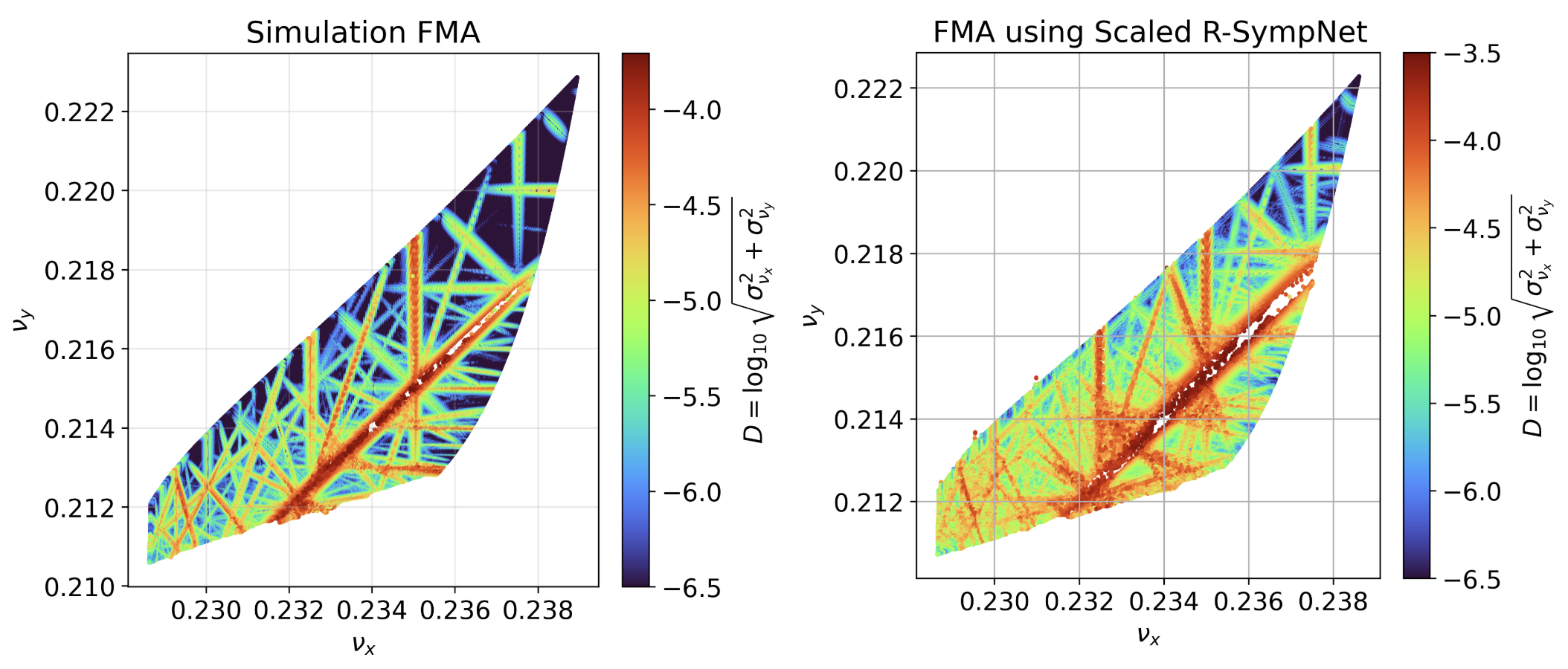}
    \caption{Left plot shows the tune footprint from simulation data. Right plot shows the tune footprint calculated from 1-turn scaled R-SympNet model. The diffusion index was calculated according to \cite{xu2024enhanced}.}
    \label{fig:FMA_1-turn}
\end{figure*}

Each plateau represents the best model of the map so far, and the spiking represents the model's attempts at finding a better potential representation of the map. The training is halted when little improvement to the loss function is shown and the un-normalized loss is comparable to the magnitudes of the data. The Jacobian is then found, the hybrid model is implemented, and the hybrid model is applied to the data to prepare for training the residual, as shown in the top row of Figure~\ref{fig:nonlinear_difference.png}. 

 % and a learning rate of $10^{-4}$ for an additional 20K epochs

\begin{figure}[!ht]
    \centering
    \includegraphics[width=\columnwidth]{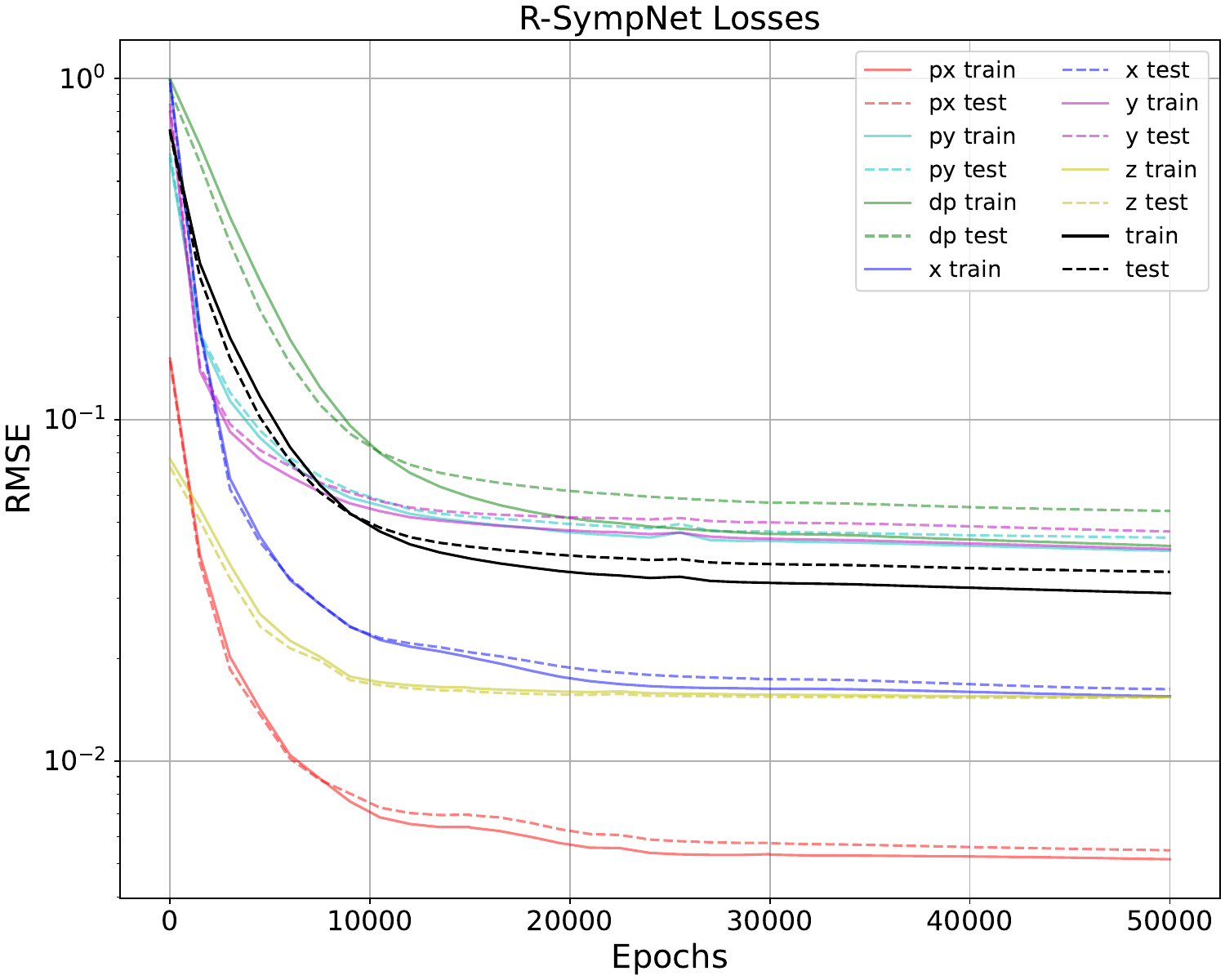}
    \caption{Scaled R-SympNet Loss function calculated according to Equation~\ref{eq: R-SympNet Loss Function}. The solid and dashed lines indicate train/test losses respectively. The black curve displays overall RMSE loss.}
    \label{fig:R-SympNet_Losses}
\end{figure}

A scaled R-SympNet is then trained using a tanh activation function, a learning rate of $10^{-3}$ for 30K epochs. An output scale of $10^{-10}$ was determined using Equation~\ref{eq: r(c)} and $c_I = 10^{-2}$. The SympNet was ran with eight layers and a width of 32, though as the size of the model (length and/or width) increases, the model fits the data more closely. The loss function is shown in Figure~\ref{fig:R-SympNet_Losses} along with component-wise losses. The loss was taken every $1000^{\text{th}}$ epoch. The same data and training model is also used to train an unscaled R-SympNet ($c = 1, S_I = I$) and an MLP with appropriate scaling and model size.

\begin{figure}[!ht]
    \centering
    \includegraphics[width=\columnwidth]{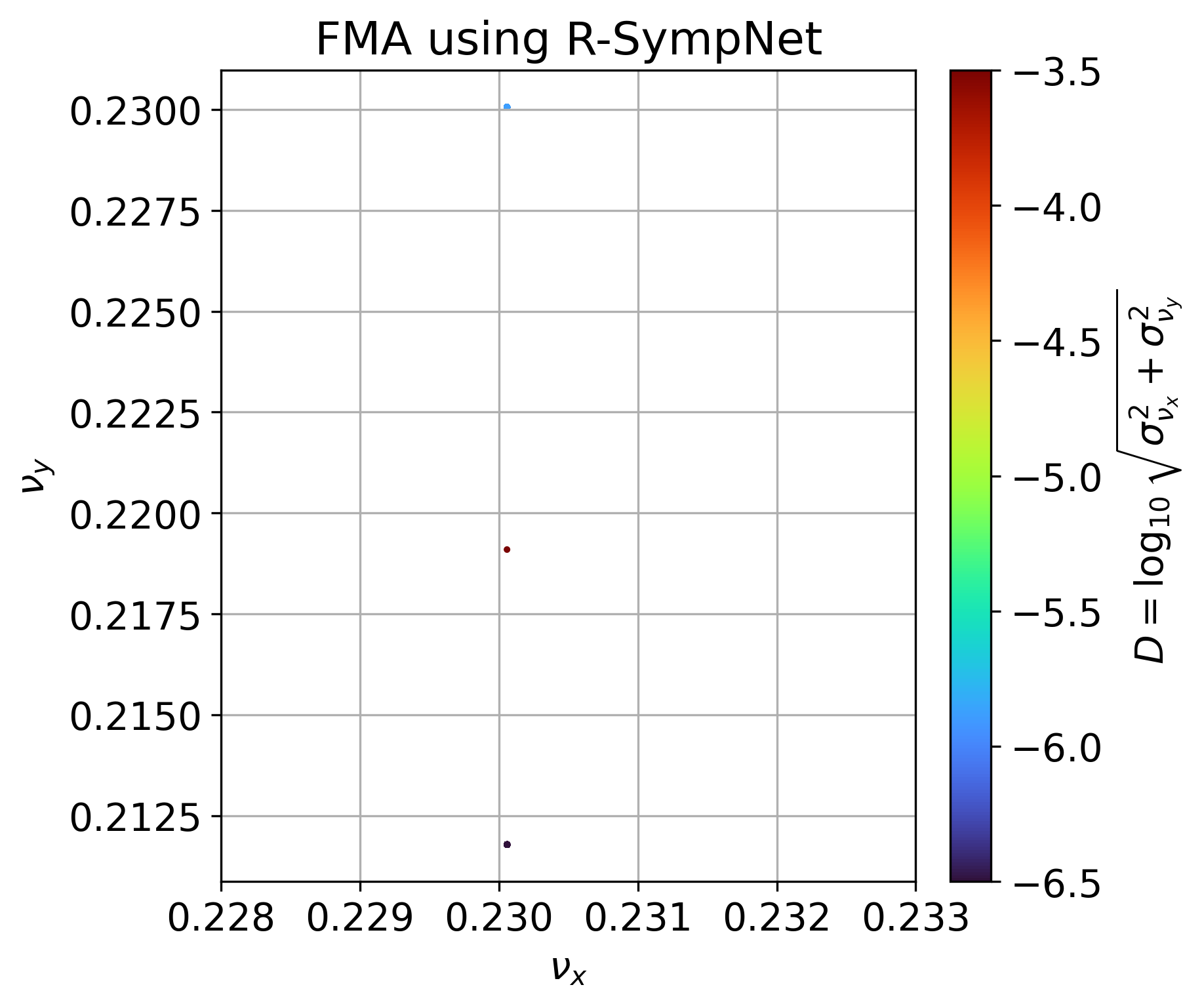}
    \caption{Tune footprint calculated from unscaled R-SympNet Loss function.}
    \label{fig:FMA_1-turn_unscaled}
\end{figure}

% The model has the hardest time learning y

% \begin{figure*}
%     \centering
%     \includegraphics*[width=\textwidth]{pictures/FMA_1-turn.png}
%     \caption{Tune footprint using FMA calculated from 1-turn model. The diffusion index was calculated according to \cite{xu2024enhanced}.}
%     \label{fig:FMA_1-turn}
% \end{figure*}

After the scaled and unscaled R-SympNet, it and the hybrid model is used to create rolled-out Turn-by-turn (TBT) data. Initial conditions of $500 \times 500$ particles are created from $(0, 6\sigma_x) \times (0, 6\sigma_y)$ with a longitudinal offset $z = 3\sigma_z$.

% The FMA was calculated in parallel with a chunk size of 2000 trajectories.

For evaluating the nonlinear dynamics of the system, Frequency Map Analysis looks into beam stability and resonances and is especially useful in studying WS dynamics \cite{frequencymapanalysis}. The frequency of the TBT data is computed using the NAFF algorithm \cite{laskar1990chaotic}. A Hanning window \cite{xu2024enhanced} was used to calculate the tune spread over 2500-turn windows shifted 50 times by 50-turn intervals. The mean of the tunes for each trajectory were plotted in Figure~\ref{fig:FMA_1-turn} and the standard deviation of tunes were used to calculate their corresponding Diffusion index. The FMA of the simulation trajectories are also calculated using the same initial conditions and FMA parameters.

\begin{figure*}
    \centering
    \includegraphics*[width=\textwidth]{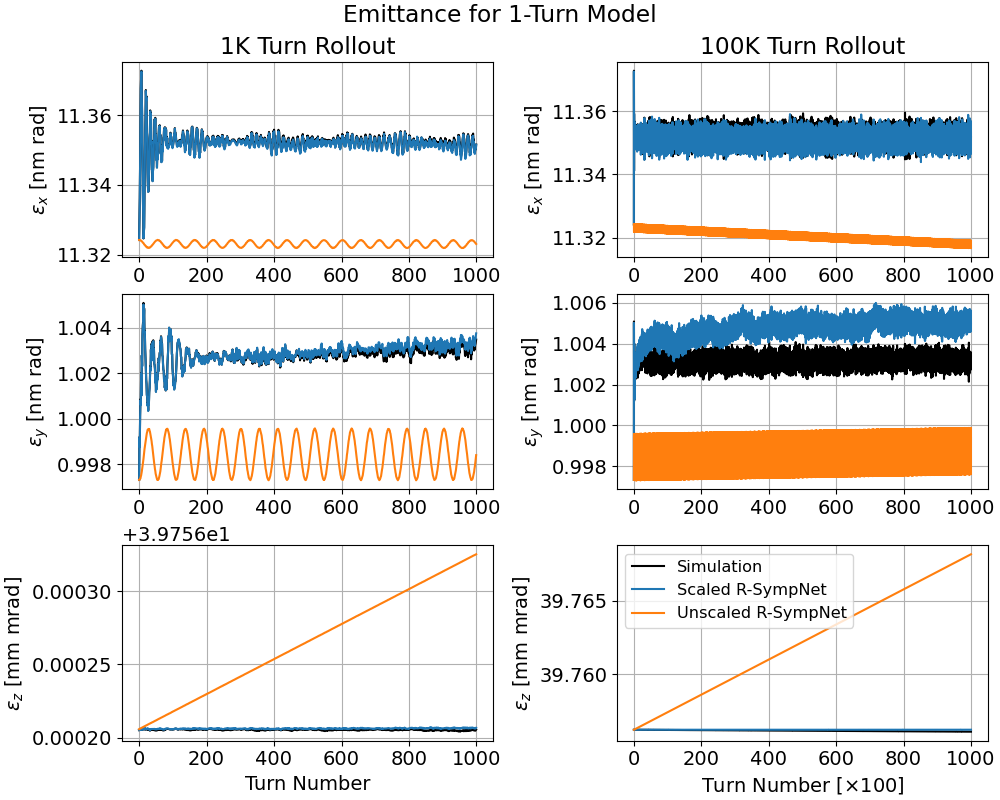}
    \caption{Emittance from 1-turn model for Simulation (black), Scaled R-SympNet (blue), and Unscaled R-SympNet (orange). The first and second columns show the emittance for each at $1000$ turns and $100,000$ turns, respectively.}
    \label{fig:Emittance_1-turn.png}
\end{figure*}

\begin{figure*}
    \centering
    \includegraphics*[width=\textwidth]{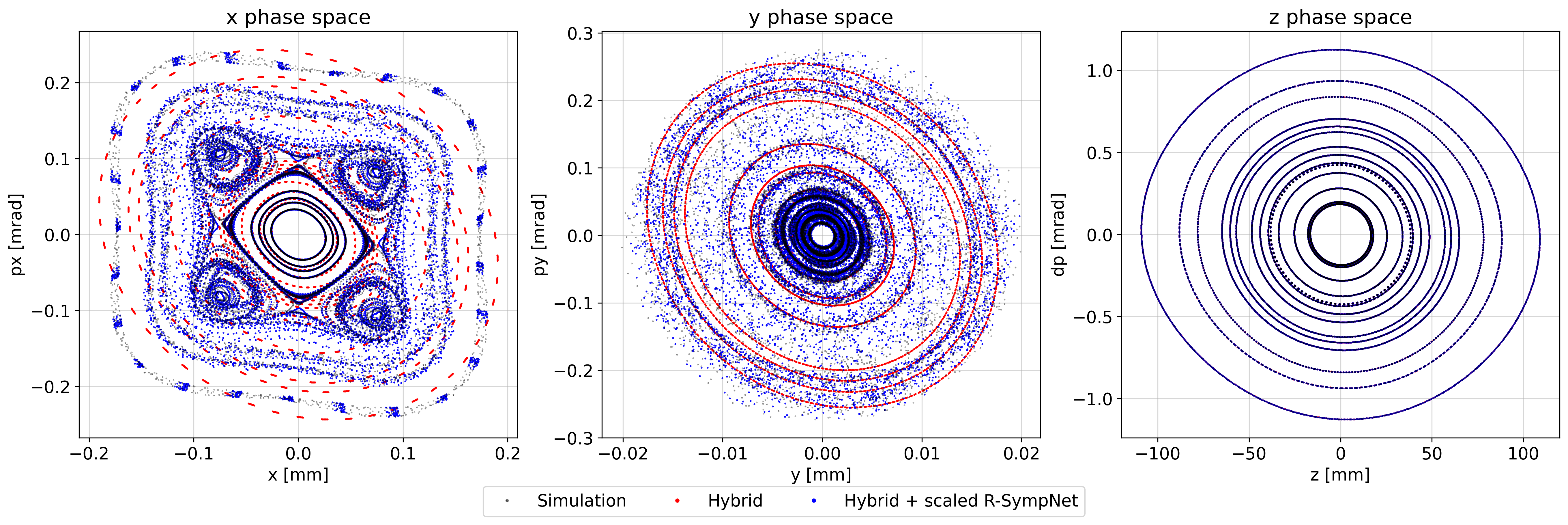}
    \caption{Phase Space of the map with electron intensity increased to $4\times10^{11}$ electrons for the first 1000 turns. 15 Trajectories from Simulation (black), Hybrid Model (red), and Hybrid Model with Scaled R-SympNet (Blue, model 2) are plotted together, with 5 trajectories each from $a_\sigma = \{0.5, 1, 2\}$.}
    \label{fig:PS_Ne4e11_paper.png}
\end{figure*}

\begin{figure*}
    \centering
    \includegraphics*[width=\textwidth]{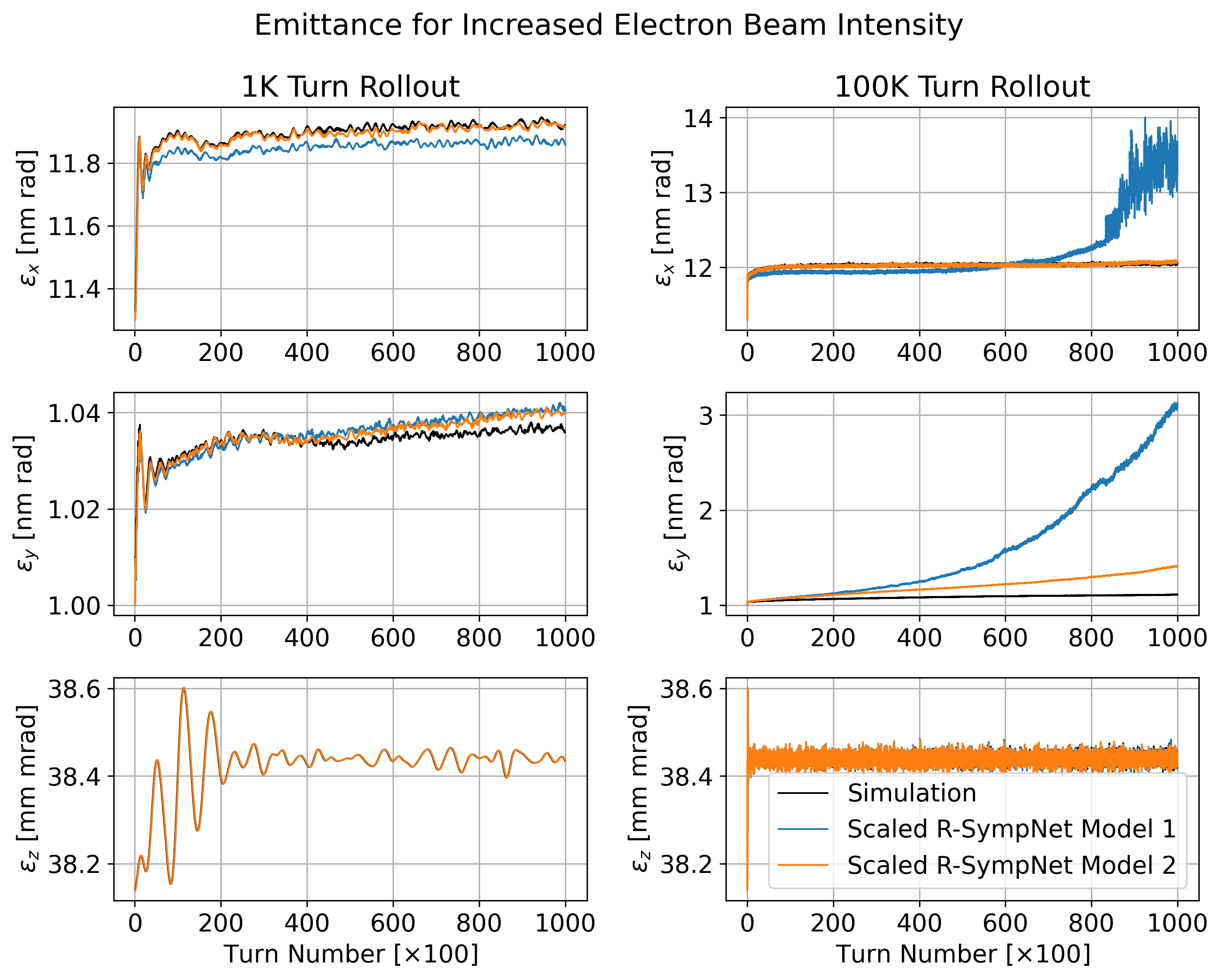}
    \caption{Emittance from 1-turn model with electron intensity increased to $4\times10^{11}$ electrons for Simulation (black), Scaled R-SympNet Model 1 (in blue) and Model 2 (orange). Model 1 refers to the scaled R-SympNet with the linear beam-beam effect included in the hybrid model. Model 2 has a wider model size ($w = 64$) and increased phase space coverage in its training pairs. The first and second columns show the emittance for each at $1000$ turns and $100,000$ turns, respectively.}
    \label{fig:Emittance_Ne4e11.png}
\end{figure*}

% \begin{table}[t]
%     \centering
%     \caption{Emittance Growth represented as slopes with respect to turn number for Simulation, Scaled R-SympNet (R-SNN), Unscaled R-SympNet, and MLP; measured from 200 to 100K turns.}
%     \label{table: Emittance slopes}
%     \begin{tabular}{lccc}
%         \hline
%         \hline 
%         \textbf{Method} & \textbf{$d\epsilon_x/dN$} & \textbf{$d\epsilon_y/dN$} & \textbf{$d\epsilon_z/dN$}\\
%         \hline
%         Simulation & $-1.06\times 10^{-9}$ & $9.44\times 10^{-10}$ & $-1.31\times 10^{-9}$ \\
%         MLP & $1.71\times 10^{-3}$ & $8.43\times 10^{-5}$ & $5.49\times 10^{-6}$ \\
%         Unscaled R-SNN & $-5.19\times 10^{-8}$ & $2.93\times 10^{-9}$ & $-1.20\times 10^{-7}$ \\
%         Scaled R-SNN & $-6.36\times 10^{-11}$ & $1.03\times 10^{-8}$ & $9.37\times 10^{-12}$ \\
%         \hline
%         \hline 
%     \end{tabular}
% \end{table}

Compared to the FMA from simulation trajectories, both plots show a similar tune footprint area. The center of the beam displays the most tune shift at the top-right of the tune footprint while the trajectories farthest from the beam center towards the bottom-left display the nominal working tune. There is a small difference along the top edge and top-right of the footprint being missing due to only including $0.5\sigma$ as the smallest initial conditions for training. Adding smaller-scale initial conditions would target more particles in the middle of the beam.

If just the hybrid model was used, the tune spread would be non-existent as amplitude-detuning is caused by nonlinearities in the system. The unscaled R-SympNet is also unable to capture the nonlinearity as shown in Figure~\ref{fig:FMA_1-turn_unscaled}. Most of the points lie near the working point of the map, showing that the unscaled SympNet was nearly incapable to find a nonlinear solution better than the hybrid one. The unscaled SympNet seems to learn outlier frequencies to try to match the trajectories, but due to probably the size of the learning kick, cannot learn trajectories within a finer frequency step size. 

Figure~\ref{fig:FMA_1-turn} also demonstrates the models' ability to recreate the major resonances listed in Equation~\ref{eq: Major Resonances}. Other resonances are also captured such as the $6\nu_x - 2\nu_y - 3\nu_z = 1$ as also shown in \cite{xu2026dynamic}, along with many other minor resonances. The center of the beam displays the most stable region while the trajectories farther from the beam center display relatively more unstable regions, yet more stable than resonance lines. The model overall shows an approximately accurate representation of the nonlinearities of the system when compared to true simulations.

The simulation's footprint is also much more stable. This is due to modeling errors adding up with many turns. The model, when ran with slightly different initial conditions, can also produce varying minor resonances, however the major resonances stay consistent. Additionally, one major resonance that the scaled R-SympNet doesn't produce consistently as well is the $14\nu_y - 2\nu_z = 3$. These demonstrates that even though the FMA is reproduced reasonably well, the model still shows imperfections in fully modeling the map.

% The model, when ran for difference settings, show varying minor resonances 

% \begin{equation}
%     N_{req} = N_w + (N_i - 1)N_{skip}
% \end{equation}
% The second moments of this beam was calculated in parallel with a chunk size of 1000 trajectories for 100K turns,

Long-term nonlinear dynamics can be evaluated by measuring the emittance over time. The emittance was calculated using an initial gaussian beam of 100K particles with a cutoff of four sigma in the transverse direction and a cutoff at the separatrix for the longitudinal data. The second moments of this beam were calculated for 100K turns, and the emittance was calculated after. The resulting emittance for the scaled R-SympNet is plotted in Figure~\ref{fig:Emittance_1-turn.png} and is compared to simulation results.
% , and the unscaled R-SympNet is also included in the plot while the emittance growths for all methods are listed in Table \ref{table: Emittance slopes}.

% Small amplitude and phase errors in the model will accumulate over time, resulting in differing emittances as shown in  from typical WS simulations \cite{xu2026dynamic}.

% \begin{equation}
%     \sigma^2_q = \frac1N \sum_i q_i^2 - \bar{q}^2
% \end{equation}

% % \langle  \rangle
% \begin{equation}
%     \epsilon_{rms} = \sqrt{ 
%     \sigma_q^2 \sigma_p^2 - \sigma^2_{qp}}
% \end{equation}

% \begin{equation}
%     M_{qq} = \sum_i (q_i - \bar{q_i})^2
% \end{equation}

Compared to simulation, the order of magnitudes for the emittances are correct for both the unscaled and scaled R-SympNet. The scaled R-SympNet models the transient state (first $200$ turns) relatively accurately as well as the first $1000$ turns, while the unscaled R-SympNet is unable to predict the nonlinear structure of the Beam-Beam map. As the number of turns increases to $100,000$, the scaled R-SympNet continues to predict a similar steady state to the simulation where the horizontal and longitudinal emittance remain overall constant. 
% This can all also be seen in Table \ref{table: Emittance slopes} along with the MLP. 
When comparing to the MLP result, despite it obtaining a low resulting RMSE when training (overall $\approx 0.01$), its inability to maintain symplectic structure makes it unable to predict the emittance well, with the slope of the transverse emittance measured by MLP being $10^5$ times that of simulation. And despite the unscaled R-SympNet having a higher measured RMSE than the other models (overall $\approx 0.5$), it is able to find a map that is symplectic and maintains a rough estimate of a constant emittance even after $100,000$ turns. This demonstrates the scaled R-SympNet's usefulness for training a surrogate model of this map, borrowing methods from both unscaled R-SympNet and an MLP with preprocessed data.

However, the model predicts an increasing vertical emittance. This is mainly due to the nature of the flat beam; the beam size for the vertical is much smaller than the horizontal. The vertical phase space therefore undergoes more diffusion from the beam-beam effects than the horizontal and becomes sensitive to more chaotic behaviors, making the map more difficult to learn. This is also to be expected as the SympNet is a symplectic integrator, and according to backward error analysis, the SympNet model is only a symplectic approximation to the true map \cite{tapley2024symplectic}. Although the error in phase and amplitude are small, these errors accumulate over many turns. This difficulty in learning emittances long term has also been shown in  in \cite{wan2025symplectic}, where the GAN model, while symplectic, produces an emittance with a larger slope than the simulation's over time. Therefore, nonlinear, chaotic systems will always deviate from the true system after a certain time, and more sophisticated training methods and deeper models can help improve accuracy of the model and emittance.

% When running the model for different initial settings, the emittance curve will hold the same order of magnitude. The slope of the curves will vary but will also retain the same order of magnitude as the one shown here.
% plot different emittances in one plot?

\subsection{\label{sec:Electron Intensity Map} Electron Intensity Map}

To demonstrate the capability of the scaled R-SympNet, additional complexity was added to the beam-beam map. The electron beam intensity was increased from $1.72\times10^{11} \text{ to } 4\times10^{11}$, over twice the conventional EIC strength of beam-beam effects at the IP. All other parameters in the simulation specified in Table \ref{table: beam_parameters} remain constant.

Since the optics and RF parameters do not change, one would assume that the same hybrid map, model parameters and training procedure could be used again for this map; all that changes are the data pairs ($X, Y$). When this was attempted, the emittance could be reproduced to a similar result as with Figure~\ref{fig:Emittance_1-turn.png}, where the horizontal and longitudinal emittances are reproduced and with the vertical having more trouble. However, further inspection into the phase space plots Figure~\ref{fig:PS_Ne4e11_paper.png} showed that the R-SympNet has some trouble reproducing the short term trajectories from simulation. While it is able to learn the four resonance islands due to the increased beam-beam effect, the locations of these islands were at the wrong amplitudes. This is due to the R-SympNet not learning the additional linear tune shift on the level of the previous map. 

To show this was the case, an estimated version of the current map $\hat{{M}}_e$ was obtained using the PSNN to capture the linear beam-beam effect in the resulting Jacobian. In investigating the true one-turn map ${M}$, the previous estimated map $\hat{{M}}$, and the current estimated map $\hat{{M}}_e$, the difference between the ${M}$ and $\hat{{M}}_e$ is indeed shown to be larger than the difference between ${M}$ and $\hat{{M}}$. This increased difference was enough for the scaled R-SympNet to be unable to learn the additional linear beam-beam effect. As a result, ${M}$ in the previous hybrid map is replaced with $\hat{{M}}_e$ to help train the surrogate model. 

After this change, the scaled R-SympNet was successful at recreating the phase space trajectories, specifically the correct amplitudes for the four resonance islands in the horizontal phase space plane as shown in Figure~\ref{fig:PS_Ne4e11_paper.png} (model 1 and 2 have similar PS trajectories, with model 2 being more accurate). The trajectories are not exact due to the small difference in maps between the model and simulation, yet show remarkable accuracy compared to solely using the hybrid model. The hybrid model is also accurate in reconstructing the longitudinal phase space trajectories. From the figure, one can also see the complexity behind learning the vertical phase space due to the diffusion of trajectories in the vertical plane. Therefore, the linear beam-beam tune shift had to be added in this case to accurately reproduce these islands. We refer to this learned model as model 1 in this section. 

This unfortunately created a problem in learning the emittance. Since the hybrid map is changed to include the linear beam-beam map, the R-SympNet is learning more of the map directly on a fourth-order resonance $4\nu_x = 1$, where the majority of particles within $2\sigma$ of the gaussian beam are located. This causes instabilities in beam trajectories, making it more difficult to learn the beam-beam map. These map errors compound over time. From the figure, errors from the map are mostly in the vertical plane, causing the vertical emittance to blow up first. This is gradually followed by the horizontal emittance at around $60,000$ turns as a response due to coupling effects.

To address this, a larger model was implemented with more phase space coverage in the training pairs. The width of the scaled R-SympNet was increased from $32$ to $64$. This adds more complexity into the model, but approximately doubles the time to train and apply a nonlinear transformation upon inference. The data is also sampled with $20$ random pairs from turn $0-100$ and another $20$ random pairs from $10,000-10,100$. According to Figure~\ref{fig:Emittance_Ne4e11.png}, the vertical emittance in simulation grows substantially after $10,000$ turns, and the amplitudes of phase space trajectories also grow. Therefore, a larger portion of the phase space could be covered to help train the model. This model is referred to as model 2 in this section.

According to Figure~\ref{fig:Emittance_Ne4e11.png}, while not perfect, model 2 improves the errors of the map from model 1, decreasing the horizontal and vertical emittance growth substantially. From training, doubling the width of the model improves errors more than increasing phase space coverage, nevertheless they both improve 1-turn model accuracy. However, the slope of the vertical emittance produced by model 2 is still larger than the simulation, albeit smaller than model 1, and would effect modeling long term, which could also be explained by the flat beam ratio. Of course, a larger model and more strategic training and loss function can help decrease errors even further. The accuracy of the trajectories across resonance islands also naturally improves after these changes. This demonstrates the ability for the scaled R-SympNet to approximately model complex beam-beam maps with a relatively strong beam-beam effect, where the size of the model and choice of data determines the accuracy of long term errors.

% This explains the R-SympNet's trouble to learn the vertical phase space and predict the vertical emittance as the slope of the vertical emittance in Table is higher than in Table.

\section{\label{sec:Discussion} Discussion}

In Section \ref{sec:Results}, we demonstrate that the minute nonlinearities provided by the beam-beam effect can be modeled with a scaled R-SympNet, improving upon the regular R-SympNet, as shown by resulting FMA and emittances. This shows the effectiveness of the scaling parameters in the SympNet. We also show that different, more complicated beam-beam maps can be approximated up to a certain amount of turns and capture resulting resonance islands while retaining symplecticity, provided enough data pairs and sufficient model size. High modeling accuracy was shown for the horizontal and longitudinal case, however, the vertical case still needs some treatment. Nevertheless, this ultimately shows the capability for scaled R-SympNets to model symplectic surrogate maps to a certain degree for one-turn nonlinear dynamical systems, even if the potential function is highly nonlinear.

The amount of turns to use during training depends on how much phase space coverage is needed. If beam trajectories do not blow up in emittance, the model would only need to be trained on the turns leading up to the largest amplitude the trajectory reaches. However, if the phase space increases as shown by the emittance in Figure~\ref{fig:Emittance_Ne4e11.png}, one would need as many turns as possible for the model to handle increasingly larger amplitude trajectories. The spread of initial conditions also depends on the map's effects at varying amplitude. In this paper, $a_\sigma = \{0.5, 1, 2, 3, 4, 5\}$. If only $a_\sigma = 5$ was used, the FMA plot would only capture the bottom left portion of the tune footprint. It is therefore also safe to assume that increasing the number of initial conditions as well as the number of $a_\sigma$ will help the map cover more possible trajectories.

The resulting phase space trajectories from Figure~\ref{fig:PS_Ne4e11_paper.png} align with the results provided by similar experiments with field-line maps and space charge \cite{burby2021fast, wan2025symplectic} even though different symplectic models, the H\'{e}nonNet and GAN, were used. From Burby, the results from the perturbed Hamiltonian and resonant magnetic perturbation, while two-dimensional, show analogous phase space trajectories that can be modeled around various resonance islands. Since H\'{e}nonNets are also dense in the space of symplectomorphisms \cite{turaev2003polynomial}, they are also able to represent non-separable Hamiltonians as well as the R-SympNet. If H\'{e}nonNets were to reproduce the results of this paper, one may also have to modify the architecture in a similar way to include scaling parameters, as the coordinates of the systems studied in \cite{burby2021fast} are on an order of magnitude of unity.

The problem with ridge SympNets regardless of scaling is their computational efficiency on a GPU when compared to MLPs. Both SympNets and MLPs have a sequential structure in their model architecture. However, larger-sized models such as MLPs has the advantage of performing fast, dense matrix calculations through parallelism with GPUs, whereas smaller-sized models such as SympNets can suffer from overhead calculations from structured transformations in Equation~\ref{eq: scaled ridge potential}, and can overshadow any parallel computation from the GPU. 

\begin{figure}[!ht]
    \centering
    \includegraphics[width=\columnwidth]{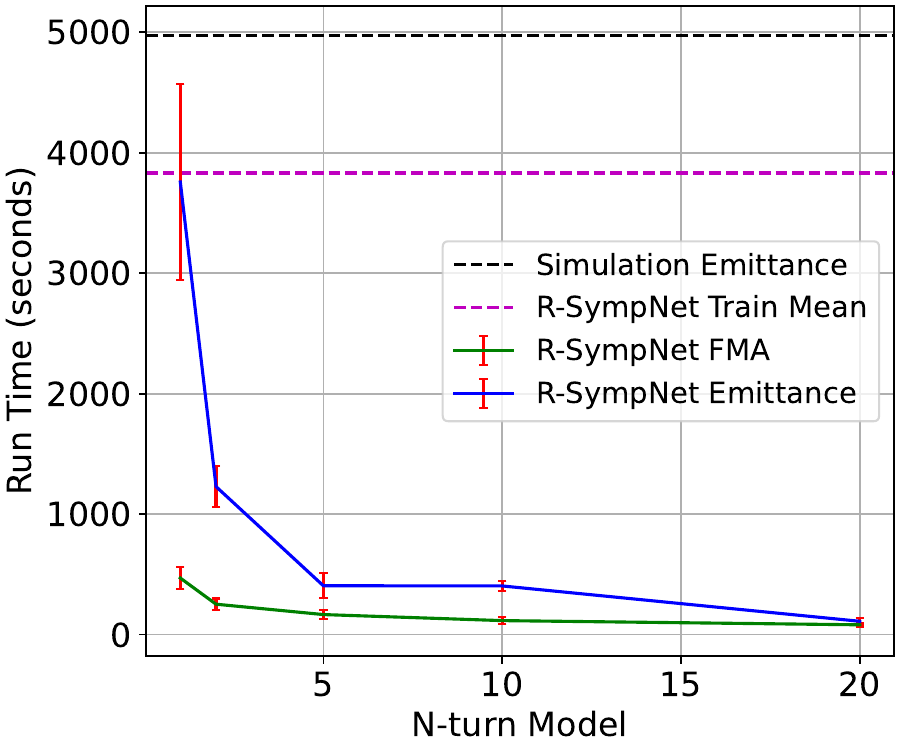}
    \caption{Run Times with respect to N-turn Models for R-SympNet Training ($3831 \pm 253$), R-SympNet FMA, and R-SympNet and Simulation ($4971 \pm 122$) emittance calculations. FMA is ran to 5000 turns, while emittance is ran to 100K turns for both. All models have eight layers with a width of 32, and are trained with 40 pairs for 30K epochs on the amd20-v100 GPU. The emittance from simulation was calculated with a CPU on 32 threads.}
    \label{fig:N-turn Run Time}
\end{figure}

The resulting run times for the scaled R-SympNet can be seen in Figure~\ref{fig:N-turn Run Time}, where the 1-turn model takes approximately an hour to train an accurate model, and another hour to obtain an emittance calculation. Collecting training pairs from the WS simulation takes seconds since only around 100 turns were needed for training. These run times are also similar for the increased electron intensity. An emittance calculation for WS simulation takes around 5000 seconds on a CPU with 32 threads. In terms of amortized costs, the scaled R-SympNet seems to have a shorted run time than simulation when calculating emittance. However, it has recently been shown that on an optimized GPU setup and Faddeeva solver via Weideman approximation, the WS simulation can calculate emittance in about an hour for 1M turns \cite{kan2026faddeeva}. Therefore, much improvement is needed to compete with simulation in terms of run time. A more strategic modification to the R-SympNet architecture or better integration with the GPU in training or inference could help with computational efficiency without sacrifice to symplecticity or accuracy. H\'enonNets could also help in this regard, as it is documented that although H\'enonNets train slower than SympNets, their training on inference can be much faster on GPU \cite{burby2021fast}.

\begin{figure}[!ht]
    \centering
    \includegraphics[width=\columnwidth]{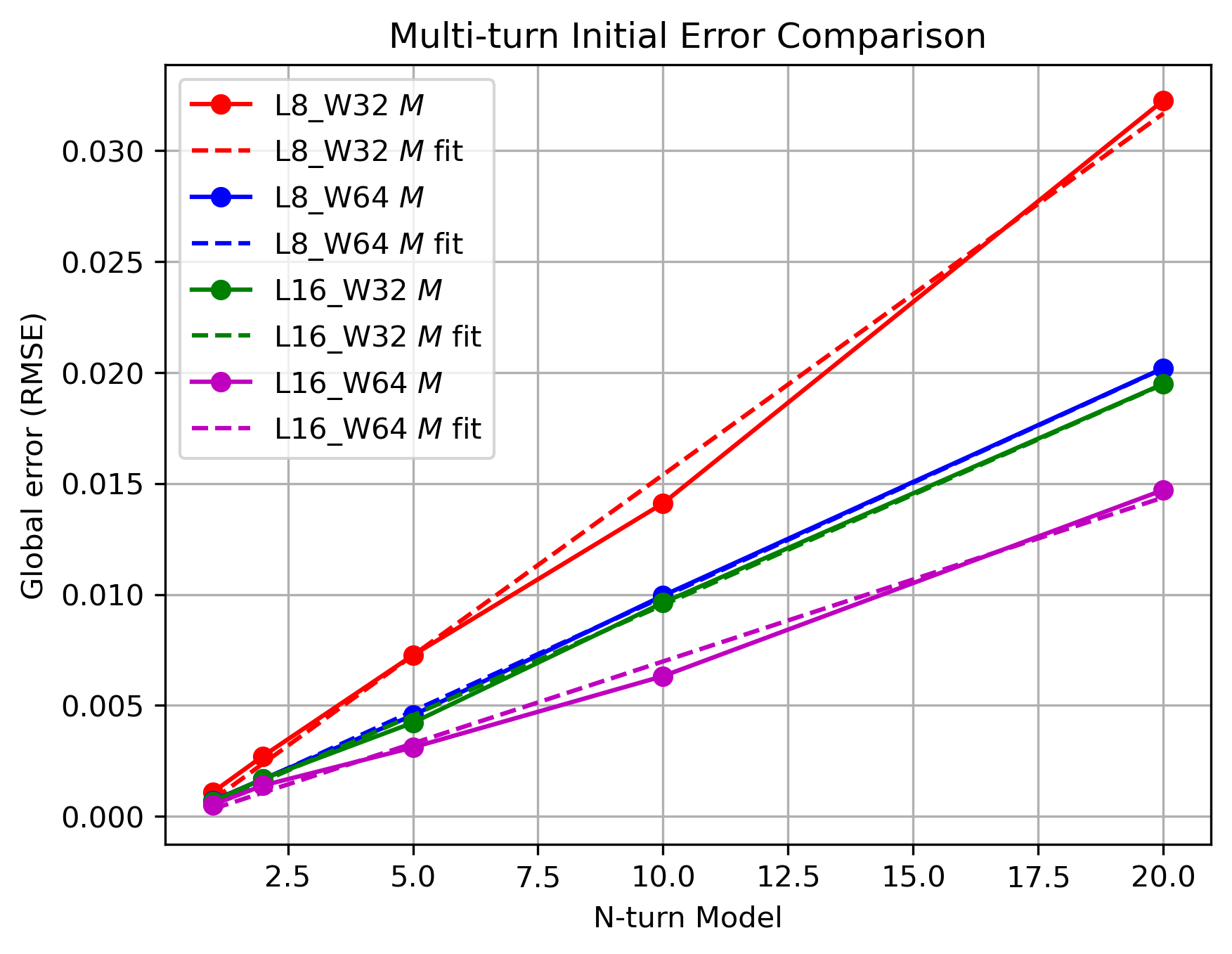}
    \caption{RMSE of one step ($N^{\text{th}}$ turn) with respect to the N-turn Models. RMSE and linear trends are shown for different model sizes.}
    \label{fig:N-turn accuracy}
\end{figure}

It can also be shown from Figure~\ref{fig:N-turn Run Time} that extending the 1-turn model to an N-turn model leads to a decrease in run time for inference calculations with similar compute resources and model sizes. An N-turn model trains pairs that are $N$ turns apart, needing fewer steps to reach a certain turn number. However, the accuracy decreases as shown in Figure~\ref{fig:N-turn accuracy}. The RMSE of one step of the model increases linearly with increasing $N$. Models where the product of the length and width are equal will have similar RMSE curves due to the sequential architecture of the R-SympNet. It is also shown that larger models can decrease the RMSE, with higher $N$ decreasing faster than lower $N$. However it is not enough to justify a potential speed up without a sacrifice in accuracy, even in the case where $N = 2$. Therefore, one might need to shift machine learning paradigms in order to improve accuracy and make N-turn models useful for future applications.

% \subsection{\label{sec:Maps with Noise} Maps with Noise}
% Experimental Noise will also be a hindrance when measuring the residual model, especially since the effects of nonlinearities in TBT data are weak compared to the linear. Noise-removal algorithms, unless symplectic, will also not help in this case. Therefore, these models should find relatively more use for simulation work.

A future study for scaled R-SympNets is modeling systems with noise. If the noise is implemented in a symplectic manner, the system remains symplectic. For example, electron beam ripple can be applied to the electron beam sizes. Since R-SympNets can model beam-beam system to a certain degree of accuracy, they should be able to qualitatively distinguish between different maps. The insertion of sextupoles into the map and increasing vertical beta function at the IP has been shown to generate vertical dynamic focusing under a $5\%$ electron beam size fluctuation \cite{xu2026dynamic}. Learning the maps for these systems can reproduce the general emittance trends as well as the relationship between vertical emittances between these systems. This is similar to how the General Adversarial Network model was able to qualitatively demonstrate the reduced emittance growth as the number of macro-particles increase for a system with space charge \cite{wan2025symplectic}. However, SympNets are only able to model autonomous systems $\Phi(Z)$ that are time-independent, and are not flexible enough to include external parameters that could change the map. Therefore, the architecture would have to be modified to take in extra parameters to account for time-dependent variables, for example $\Phi(Z; e_x,e_y)$, where $e_{x, y}$ is an external variable representing electron beam ripple parameter. Such noise based systems in beam-beam maps such electron ripple could then be modeled or studied with a noise analysis.

This formulation could also be extended to Strong-Strong (SS) Simulations using SympNets against simulation for potential speed up. SS Simulations use Particle-In-Cell techniques from BeamBeam3D codes \cite{qiang2004parallel} where the map shows a stronger nonlinearity due to an additional electron beam and collective effects, increasing computational complexity. This study shows potential in modeling such maps since SS maps are evaluated for a shorter amount of turns, but since more complex maps require larger models for WS simulations and since SS requires more degrees of freedom, stronger methods and improvements in WS simulations would primarily need to be studied further.

\section{\label{sec:Conclusion} Conclusion}

In this paper, we have demonstrated that the scaled R-SympNet can be utilized in reconstructing approximate maps for weak-strong simulations while accounting for symplectic constraints. This was done by learning the residual map after separating from the hybrid map (linear one turn map with the longitudinal map). The learning of the small canonical coordinates with different magnitudes provided by the beam-beam data was successful due to the scaling factors withing the R-SympNet, which include input scaling, output scaling, and initial scaling. Input scaling puts each coordinate on a similar magnitude relative to each other while preserving symplecticity, output scaling scales coordinates closer to unity, and initial scaling scales the initial machine learning weights. This is also shown to be done using a relatively small amount of turn pairs and particles compared to the simulation itself.

The learned nonlinearity can be shown when looking at the resonances and tune footprint area of the resulting FMA plot, where nonlinear effects were approximately similar to that of the original plot. When measuring long-term quantities such as emittance, strategic training is critical for an accurate representation of the moment calculations. The more turns the user requests, the more accurate the model needs to be. For 100K turns, our setup and learned model was demonstrated to be good enough, but for more turns a more accurate model would need to be learned.

The scaled R-SympNet was also able to approximately learn a more complex Beam-Beam system. This was demonstrated by increasing the electron intensity more than twice the original amount. The model was able to reconstruct important features of the phase space including resonance islands in the horizontal and diffusive effects in the vertical phase space trajectory. Not only is the scaled R-SympNet able to accurately model the resonance islands, it is also able to reconstruct the emittance to around $100,000$ turns horizontally and longitudinally and around $10,000$ turns vertically from model 2. In both cases, it was shown the vertical emittance had the most difficulty mainly due to the diffusion in the vertical direction and flatness of the beam.

This paper shows the potential of scaled SympNets to be studied and for future applications. H\'enonNets and other SympNets could be developed and compared to R-SympNets in terms of computational accuracy and speed, and future studies might be able to become more computationally efficient than simulation with similar accuracy. Maps containing determinable noise such as electron ripple and Intra-Beam Scattering could also be modeled using non-autonomous SympNets. Potential speed-up in Beam-Beam Simulations is shown to be possible with further study. This could be helpful for Strong-Strong Simulations where the map contains more complexity and simulations are slower to run. 

This paper provides a modeling framework for developing symplectic surrogate models for complex, simulated systems in accelerators such as the upcoming EIC. They are not only useful in Beam-Beam simulations but potentially for systems where modeling with small canonical coordinates with different magnitudes is required. 

\section{\label{sec:Acknowledgments} Acknowledgments}

This material is based upon work supported by the U.S. Department of Energy, Office of Science, Office of High Energy Physics,  under Award Number DE-SC0018362. The authors also thank Yongjun Li for further proofreading, especially on Section~\ref{sec:SympNets}.

\section{\label{sec:Data Availability} Data Availability}
The data are available from the authors upon reasonable request. The code for using the scaled SympNet can be found here: \href{https://github.com}{WillFung7/Scaled\_SympNets.git}

\bibliography{apssamp}% Produces the bibliography via BibTeX.

@PREAMBLE{
 "\providecommand{\noopsort}[1]{}" 
 # "\providecommand{\singleletter}[1]{#1}%" 
}

@article{herr2016beam,
  title={Beam-beam effects},
  author={Herr, Werner and Pieloni, Tatiana},
  journal={arXiv preprint arXiv:1601.05235},
  year={2016},
  doi={10.48550/arXiv.1601.05235}
}

@article{Papaphilippou1999,
  title = {Weak-strong beam-beam simulations for the Large Hadron Collider},
  author = {Papaphilippou, Y. and Zimmermann, F.},
  journal = {Phys. Rev. ST Accel. Beams},
  volume = {2},
  issue = {10},
  pages = {104001},
  numpages = {14},
  year = {1999},
  month = {Oct},
  publisher = {American Physical Society},
  doi = {10.1103/PhysRevSTAB.2.104001},
  url = {https://link.aps.org/doi/10.1103/PhysRevSTAB.2.104001}
}

@article{hirata1992symplectic,
  title={A symplectic beam-beam interaction with energy change},
  author={Hirata, Kohji and Moshammer, Herbert W and Ruggiero, Francesco},
  journal={Part. Accel.},
  volume={40},
  number={KEK-92-117},
  pages={205--228},
  year={1992},
  publisher={CERN-PRE-92-064}
}

@article{hirata1995analysis,
  title={Analysis of beam-beam interactions with a large crossing angle},
  author={Hirata, Kohji},
  journal={Physical review letters},
  volume={74},
  number={12},
  pages={2228},
  year={1995},
  publisher={APS}
}

@techreport{bassetti1980closed,
  title={Closed expression for the electrical field of a two-dimensional Gaussian charge},
  author={Bassetti, M and Erskine, George A},
  institution = "CERN",
  reportNumber= "CERN-ISR-TH-80-06, ISR-TH-80-06",
  year={1980}
}

@article{xu2024enhanced,
  title={Enhanced beam-beam modeling to include longitudinal variation during weak-strong simulation},
  author={Xu, Derong and Morozov, Vasiliy S and Sagan, David and Hao, Yue and Luo, Yun},
  journal={Physical Review Accelerators and Beams},
  volume={27},
  number={6},
  pages={061002},
  year={2024},
  publisher={APS},
  doi={10.1103/PhysRevAccelBeams.27.061002}
}

@article{burby2021fast,
  title={Fast neural Poincar{\'e} maps for toroidal magnetic fields},
  author={Burby, Joshua William and Tang, Qi and Maulik, Romit},
  journal={Plasma Physics and Controlled Fusion},
  volume={63},
  number={2},
  pages={024001},
  year={2021},
  publisher={IOP Publishing},
  doi={10.1088/1361-6587/abcbaa}
}

@article{jin2020sympnets,
  title={SympNets: Intrinsic structure-preserving symplectic networks for identifying Hamiltonian systems},
  author={Jin, Pengzhan and Zhang, Zhen and Zhu, Aiqing and Tang, Yifa and Karniadakis, George Em},
  journal={Neural Networks},
  volume={132},
  pages={166--179},
  year={2020},
  publisher={Elsevier},
  doi={10.1016/j.neunet.2020.08.017}
}

@article{tapley2024symplectic,
  title={Symplectic neural networks based on dynamical systems},
  author={Tapley, Benjamin K},
  journal={arXiv preprint arXiv:2408.09821},
  year={2024},
  doi={10.48550/arXiv.2408.09821}
}

@article{xu2021synchrobetatron,
  title={Synchrobetatron resonance of crab crossing scheme with large crossing angle and finite bunch length},
  author={Xu, Derong and Hao, Yue and Luo, Yun and Qiang, Ji},
  journal={Physical Review Accelerators and Beams},
  volume={24},
  number={4},
  pages={041002},
  year={2021},
  publisher={APS},
  doi={10.1103/PhysRevAccelBeams.24.041002}
}

@article{lee1994single,
  title={Single particle dynamics at synchro-betatron coupling resonances},
  author={Lee, SY},
  journal={Physical Review E},
  volume={49},
  number={6},
  pages={5706},
  year={1994},
  publisher={APS},
  doi={10.1103/PhysRevE.49.5706}
}

@article{xu2026dynamic,
  title={Dynamic Focusing to Suppress Emittance Transfer in Crab-Crossing Flat Beam Collisions},
  author={Xu, Derong and Berg, J Scott and Blaskiewicz, Michael M and Hao, Yue and Luo, Yun and Montag, Christoph and Nagaitsev, Sergei and Podobedov, Boris and Ptitsyn, Vadim and Willeke, Ferdinand and others},
  journal={Physical Review Letters},
  volume={136},
  number={13},
  pages={135001},
  year={2026},
  publisher={APS},
  doi={10.1103/rf7b-96z1}
}

@article{greydanus2019hamiltonian,
  title={Hamiltonian neural networks},
  author={Greydanus, Samuel and Dzamba, Misko and Yosinski, Jason},
  journal={Advances in neural information processing systems},
  volume={32},
  year={2019}
}

@article{chen2019symplectic,
  title={Symplectic recurrent neural networks},
  author={Chen, Zhengdao and Zhang, Jianyu and Arjovsky, Martin and Bottou, L{\'e}on},
  journal={arXiv preprint arXiv:1909.13334},
  year={2019},
  doi={10.48550/arXiv.1909.13334}
}

@article{turaev2003polynomial,
  title={Polynomial approximations of symplectic dynamics and richness of chaos in non-hyperbolic area-preserving maps},
  author={Turaev, Dmitry},
  journal={Nonlinearity},
  volume={16},
  number={1},
  pages={123--135},
  year={2003},
  doi={10.1088/0951-7715/16/1/308}
}

@book{geron2022hands,
  title={Hands-on machine learning with Scikit-Learn, Keras, and TensorFlow},
  author={G{\'e}ron, Aur{\'e}lien},
  year={2022},
  publisher={" O'Reilly Media, Inc."}
}

@article{li2020neural,
  title={Neural canonical transformation with symplectic flows},
  author={Li, Shuo-Hui and Dong, Chen-Xiao and Zhang, Linfeng and Wang, Lei},
  journal={Physical Review X},
  volume={10},
  number={2},
  pages={021020},
  year={2020},
  publisher={APS},
  doi={10.1103/PhysRevX.10.021020}
}

@article{frequencymapanalysis,
  title = {Application of frequency map analysis to beam-beam effects study in crab waist collision scheme},
  author = {Shatilov, Dmitry and Levichev, Eugene and Simonov, Evgeny and Zobov, Mikhail},
  journal = {Phys. Rev. ST Accel. Beams},
  volume = {14},
  issue = {1},
  pages = {014001},
  numpages = {13},
  year = {2011},
  month = {Jan},
  publisher = {American Physical Society},
  doi = {10.1103/PhysRevSTAB.14.014001},
  url = {https://link.aps.org/doi/10.1103/PhysRevSTAB.14.014001}
}

@article{laskar1990chaotic,
  title={The chaotic motion of the solar system: A numerical estimate of the size of the chaotic zones},
  author={Laskar, Jacques},
  journal={Icarus},
  volume={88},
  number={2},
  pages={266--291},
  year={1990},
  publisher={Elsevier},
  doi={10.1016/0019-1035(90)90084-M}
}

@article{qiang2004parallel,
  title={A parallel particle-in-cell model for beam--beam interaction in high energy ring colliders},
  author={Qiang, Ji and Furman, Miguel A and Ryne, Robert D},
  journal={Journal of Computational Physics},
  volume={198},
  number={1},
  pages={278--294},
  year={2004},
  publisher={Elsevier}
}

@article{kan2024validation,
  title={Validation of the slice model in beam-beam simulations},
  author={Kan, Yi-Kai and Qiang, J},
  journal={IPAC},
  year={2024},
  doi={10.18429/JACoW-IPAC2024-THPC78}
}

@techreport{osti_1765663,
  author       = {Willeke, Ferdinand and Beebe-Wang, J.},
  title        = {Electron Ion Collider Conceptual Design Report 2021},
  institution  = {Brookhaven National Laboratory (BNL), Upton, NY (United States); Thomas Jefferson National Accelerator Facility (TJNAF), Newport News, VA (United States)},
  doi          = {10.2172/1765663},
  url          = {https://www.osti.gov/biblio/1765663},
  place        = {United States},
  year         = {2021},
  month        = {02}
}

@techreport{kan2026faddeeva,
    author      = {Yi-Kai Kan and Derong Xu},
    title       = {A Julia Implementation of the Faddeeva Function
                   for Efficient GPU Evaluation with Application
                   to Beam--Beam Simulations},
    institution = {Brookhaven National Laboratory},
    number      = {BNL-230328-2026-TECH},
    year        = {2026},
    month       = oct,
    url         = {https://technotes.bnl.gov/PDF?publicationId=230328}
}

@article{wan2025symplectic,
  title={Symplectic machine learning model for fast simulation of space-charge effects},
  author={Wan, Jinyu and Qiang, Ji and Hao, Yue},
  journal={Physical Review Accelerators and Beams},
  volume={28},
  number={7},
  pages={074602},
  year={2025},
  publisher={APS}
}

@book{wiedemann2015particle,
  title={Particle accelerator physics},
  author={Wiedemann, Helmut},
  year={2015},
  chapter={9},
  publisher={Springer Nature}
}

\end{document}